\documentclass[compsoc,conference,a4paper,10pt,times]{IEEEtran}
\IEEEoverridecommandlockouts

\usepackage{cite}
\usepackage{amsmath,amssymb}
\usepackage[table,dvipsnames]{xcolor}
\usepackage{graphicx}
\usepackage{stfloats}
\usepackage{tikz}
\usetikzlibrary{arrows.meta,positioning,patterns,calc}
\usepackage{pgfplots}
\pgfplotsset{compat=1.18}
\usepgfplotslibrary{groupplots}
\usepackage{pgfplotstable}
\usepackage{multirow}
\usepackage{wasysym}
\usepackage{booktabs}
\usepackage{pifont}
\usepackage{array}
\usepackage{xstring}
\usepackage[nolist]{acronym}
\usepackage[most]{tcolorbox}
\usepackage{tabularx}
\usepackage{enumitem}
\usepackage{xurl}
\usepackage{hyperref}

\newcommand{\para}[1]{{\noindent\textbf{#1}}}
\newcommand{\parai}[1]{{\textbf{#1}}}

\newcounter{insight}

\newtcolorbox{insightbox}{
    enhanced,
    colback=gray!10,
    colframe=gray!10,
    boxrule=0.5pt,
    arc=0mm,
    coltext=black,
    left=0mm,
    right=0mm,
    top=0mm,
    bottom=0mm,
    before skip=\baselineskip,
    after skip=\baselineskip,
}

\newcommand{\insight}[2][]{%
    \refstepcounter{insight}%
    \if\relax\detokenize{#1}\relax\else\label{#1}\fi
    \begin{insightbox}
        \textbf{Insight~\theinsight:} #2
    \end{insightbox}
}

\newcounter{takeaway}

\newtcolorbox{takeawaybox}{
    enhanced,
    frame hidden,
    arc=0mm,
    colback=color_bar2!10,
    coltext=black,
    left=0mm,
    right=0mm,
    top=0mm,
    bottom=0mm,
    before skip=\baselineskip,
    after skip=\baselineskip,
}

\newcommand{\takeaway}[2][]{%
    \refstepcounter{takeaway}%
    \if\relax\detokenize{#1}\relax\else\label{#1}\fi
    \begin{takeawaybox}
        \textbf{Takeaway~\thetakeaway:} #2
    \end{takeawaybox}
}

\newcounter{openchallenge}
\newcommand{\openchallenge}[0]{%
\refstepcounter{openchallenge}%
OC\theopenchallenge
}

\newcounter{recommendation}

\newcommand{\recommendation}[0]{%
\refstepcounter{recommendation}%
R\therecommendation
}

\newcommand{\bcircle}[1]{%
  \tikz[baseline={(char.base)}]{
    \node[
      circle,
      solid,
      draw=black,
      fill=black,
      line width=0.25mm,
      inner sep=0pt,
      minimum size=8pt,
      font=\bfseries,
      text=white
    ] (char) {#1};
  }%
}

\newcommand{\collectionGroup}[4]{%
    \ifnum#1=1 \SCIRCLE\else\SCircle\fi &
    \ifnum#2=1 \SCIRCLE\else\SCircle\fi &
    \ifnum#3=1 \SCIRCLE\else\SCircle\fi &
    \ifnum#4=1 \SCIRCLE\else\SCircle\fi
}

\newcolumntype{C}{c@{\hspace{6pt}} c@{\hspace{6pt}} c@{\hspace{6pt}} c@{\hspace{6pt}}}

\newcommand{\SCIRCLE}{\ding{108}}
\newcommand{\SCircle}{\ding{109}}
\newcommand{\SCIRcle}{\ding{119}}

\newcommand{\taxref}[1]{\hyperref[tax:#1]{\color{black}\MakeUppercase{\textbf{#1}}}}

\definecolor{color_bar1}{HTML}{5DC863}
\definecolor{color_bar2}{HTML}{35B779}
\definecolor{color_bar3}{HTML}{21918C}
\definecolor{color_bar4}{HTML}{443A83}

\definecolor{color_bar_none}{HTML}{D9D9D9}

\colorlet{lightrow}{color_bar3!10}

\newcommand{\cellhighlight}[1]{{\cellcolor{color_bar3!50}{{#1}}}}

\newcommand{\mpattern}[1]{%
  \begingroup
  \def\mycolor{color_bar1}%
  \def\myfontcolor{color_bar1!25!white}%
  \ifnum\pdfstrcmp{#1}{M}=0
    \def\mycolor{color_bar4}%
    \def\myfontcolor{color_bar4!25!white}%
  \fi
  \ifnum\pdfstrcmp{#1}{E}=0
    \def\mycolor{color_bar3}%
    \def\myfontcolor{color_bar3!25!white}%
  \fi
  \tikz[baseline=(char.base), x=1em, y=1em]{
    \fill[\mycolor] (0,0) rectangle (1,1);
    \draw[black, line width=0.4pt] (0,0) rectangle (1,1);
    \node[inner sep=0pt, text=\myfontcolor, font=\bfseries] (char) at (0.5,0.5) {\textsc{#1}};
  }%
  \endgroup
}

\newlist{taxonomy}{enumerate}{1}
\setlist[taxonomy]{
    label=(\roman*),
    leftmargin=*,
    itemsep=1pt,
    topsep=2pt,
    parsep=0pt
}

\newcommand{\highlight}[1]{{\textit{\textbf{#1}}}}

\begin{document}

\title{SoK: The Role of Metadata Recovery for Stripped Monolithic Firmware}%

\author{
    \IEEEauthorblockN{Philipp Mackensen\textsuperscript{1}, Jorik van Nielen\textsuperscript{2}, Andrea Continella\textsuperscript{2}, Veelasha Moonsamy\textsuperscript{1}}
    \IEEEauthorblockA{
        \textsuperscript{1}\textit{Ruhr University Bochum, \{philipp.mackensen, veelasha.moonsamy\}@rub.de}\\
        \textsuperscript{2}\textit{University of Twente, \{j.j.vannielen, a.continella\}@utwente.nl}
    }
}

\maketitle

\pagestyle{plain}
\thispagestyle{plain}

\begin{acronym}

    \acro{MCU}{microcontroller}
    \acrodefplural{MCU}[MCUs]{microcontrollers}

    \acro{MPU}{microprocessor}
    \acrodefplural{MPU}[MPUs]{microprocessors}

    \acro{MMU}{memory management unit}

    \acro{IoT}{internet of things}

    \acro{CRA}{cyber resilience act}

    \acro{OS}{operating system}

    \acro{RTOS}{real-time operating system}

    \acro{SDK}{software-development kit}
    \acrodefplural{SDK}[SDKs]{software-development kits}

    \acro{BSP}{board-support package}
    \acrodefplural{BSP}[BSPs]{board-support packages}

    \acro{HAL}{hardware abstraction layer}
    \acrodefplural{HAL}[HALs]{hardware abstraction layers}

    \acro{HLE}{high-level emulation}

    \acro{CFG}{control-flow graph}
    \acrodefplural{CFG}[CFGs]{control-flow graphs}

    \acro{DFG}{data-flow graph}
    \acrodefplural{DFG}[DFGs]{data-flow graphs}

    \acro{IR}{intermediate representation}
    \acrodefplural{IR}[IRs]{intermediate representations}

    \acro{fuzzing}{fuzz testing}

    \acro{SoK}{Systematization of Knowledge}

    \acro{CFG}{control-flow graph}
    \acrodefplural{CFG}[CFGs]{control-flow graphs}

    \acro{ISA}{instruction set architecture}

    \acro{API}{application programming interface}

    \acro{GPOS}{general-purpose operating system}

    \acro{TP}{true positives}

    \acro{FN}{false negatives}

    \acro{FP}{false positives}

    \acro{MMIO}{memory-mapped input/output}
\end{acronym}
\begin{abstract}
    Security analysis of stripped monolithic firmware depends on essential metadata that is often missing, such as the image base address, code and data separation, and function boundaries.
    However, analyses differ in what they recover and what they take as given, making their recovery contributions difficult to compare.
    To provide a common basis for comparison, we systematically analyze how $84$ papers handle eight metadata classes, examining challenges, prerequisites, approaches, and validation.
    Our systematization reveals that even papers relying on the same metadata can face different recovery tasks because they start from different prerequisites.
    Those prerequisites, together with the evidence each method uses to infer missing metadata, shape whether a recovery approach transfers to new firmware.
    Our validation analysis further reveals a gap between evaluation scale and the coverage of correctness checks.
    Moreover, across our literature corpus, we identify $120$ cases in which a paper describes recovering a particular metadata class, but only $42$ ($35\%$) directly validate the recovered output.
    Based on these findings, we identify open research challenges and derive recommendations for more explicit, comparable, and rigorously validated metadata recovery research.
\end{abstract}

\section{Introduction}
\label{sec:introduction}

Security analysis of embedded firmware depends on correctly interpreting the underlying firmware image.
Firmware analysis workflows, from static vulnerability analysis to emulation and re-hosting, rely on a reconstructed view of the firmware.
This reconstruction is especially challenging for monolithic firmware, where a single statically linked image combines application logic, \acp{BSP}, \ac{SDK} components, third-party libraries, and potentially a \ac{RTOS}, leaving little explicit separation between these components.
Unlike conventional desktop and server binaries, these images often lack standardized executable structures and loading context, requiring analysts to reconstruct essential program structure directly from the raw image. 
In this setting, a single vulnerability can compromise the entire device~\cite{zhao2023one,zhao2022large} and contribute to ecosystem-wide exposure, as demonstrated by vulnerabilities such as \texttt{AMNESIA:33}~\cite{forescout2020amnesia}, \texttt{Ripple20}~\cite{jsof2020ripple}, and \texttt{URGENT/11}~\cite{seri2019critical}.
Reliable analysis of these images becomes substantially more challenging when the firmware is stripped, as essential metadata, such as the image base address, code, data, and function boundaries, is often missing and must instead be recovered or supplied externally.
Two analyses can pursue the same security objective while starting from different knowledge of the firmware image.
One may infer missing metadata directly from the image, while the other receives it from an analyst or from a reverse-engineering tool.
Although both analyses may achieve comparable downstream results, they have solved different metadata recovery problems.

Prior work on stripped monolithic firmware analysis spans a wide range of analysis objectives, including identifying insecure firmware configurations and exposed attack surfaces~\cite{wen2020firmxray,sivakumaran2021argxtract}, detecting memory-management vulnerabilities~\cite{cai2025coding,gritti2022heapster}, retrofitting firmware~\cite{gustafson2023shimware}, recovering structural metadata required for downstream analysis~\cite{van2024framed,huang2024taie,huang2025moye,thomas2021cutting,tsang2024ffxe,xie2022rtosextracter,friebertshauser2021polypyus,balgavy2024firmline}, and using re-hosting to enable dynamic analysis such as \ac{fuzzing}~\cite{scharnowski2022fuzzware,seidel2023forming,scharnowski2025gdma,mera2021dice,cao2020device,clements2020halucinator,gustafson2019toward}.
Across static, dynamic, and hybrid analyses, missing metadata may be recovered through dedicated approaches, inferred within broader analysis pipelines, or supplied as an external prerequisite.
Consequently, the distinction between recovered and supplied metadata is not limited to individual approaches, but recurs across different areas of firmware analysis.
Existing surveys and systematization works examine broader challenges in firmware re-hosting, emulation, and fuzzing~\cite{wright2021challenges,fasano2021sok,asmita2025bare,yun2022fuzzing}.
Some also identify preprocessing and setup steps that overlap with metadata recovery~\cite{li2026sok}, but they confine them only in support of their respective downstream analyses, rather than systematically studying how metadata is recovered, assumed, and validated across firmware-analysis research.

These differences also complicate further failure attribution, because an apparent limitation of the proposed method may originate in the metadata available before that method even runs.
Without accounting for these starting conditions, it becomes challenging to attribute a result to a particular recovery step or judge whether an analyst could reproduce it on an unfamiliar target.

To address this gap, we ask a central question: \textit{When a paper reports analysis success on stripped monolithic firmware, which metadata did it recover, which did it take as given, and what evidence supports its recovery on new firmware?}
We examine how $84$ papers across static, dynamic, and hybrid firmware analysis handle eight metadata classes.
We organize the comparison around four dimensions: \textit{challenges} identify which metadata are addressed and how their absence is handled, \textit{prerequisites} describe what information an analysis takes as given, \textit{approaches} examine the evidence used to infer missing metadata, and \textit{validation} assesses what reported checks establish about the recovered results.
Taken together, these dimensions allow us to assess whether papers addressing the same metadata class actually solve comparable recovery problems.
This requires examining what each paper takes as given, what its approach seeks to infer, and what its evaluation establishes.
The answer depends on how each study frames the problem, which distinctions its recovery heuristics can resolve, and whether its evaluation checks the property the analysis needs.
Corpus-wide counts show where the literature concentrates its recovery effort.
Reading the papers together explains when their results support a common conclusion and when differences in assumptions, methods, or evaluation limit how far that conclusion extends.
These insights give us a basis for identifying which recovery questions remain open and what future works would need to establish to answer them.

Overall, we make the following key contributions:
\begin{itemize}
    \item \textbf{Systematization.}
    We systematically analyze metadata recovery for stripped monolithic firmware across $84$ papers along four dimensions: challenges, prerequisites, approaches, and validation.

    \item \textbf{Field-level Insights.}
    We reveal how differing prerequisites and recovery evidence complicate comparisons between studies targeting the same metadata (\S\ref{sec:challenges} to~\S\ref{sec:approaches}), and how recovery can be applied beyond the scope of its correctness validation (\S\ref{sec:validation}).
    We further synthesize these findings to identify
    broader implications for metadata recovery research
    (\S\ref{sec:discussion}).
    
    \item \textbf{Empirical Demonstrations.}
    We demonstrate how fixed recovery logic produces different results across reverse-engineering backends (\S\ref{sec:discussion:current:assumptions}), and how apparent success in base-address recovery can arise from offset assumptions shared by recovery heuristics and validation references (\S\ref{sec:discussion:principled_recovery}).
    To support open science and future work, we make the implementation used for these experiments publicly available.\footnote{\url{https://anonymous.4open.science/r/monolithic-A24C/}}

    \item \textbf{Open Challenges and Recommendations.}
    We derive open research challenges and recommendations for more rigorous, comparable, and practically relevant metadata recovery research (\S\ref{sec:discussion:open_challenges} and \S\ref{sec:discussion:recommendations}).

\end{itemize}
\section{Preliminaries and Scope}
\label{sec:preliminaries}

\subsection{Monolithic Firmware}
\label{sec:preliminaries:monolithic_firmware}
We use \textit{monolithic firmware} as an umbrella term for purpose-built embedded firmware distributed as a single, statically linked image in which application logic, system code, libraries, and drivers are tightly coupled.
This definition reflects descriptions in prior work emphasizing the integration of components within one image~\cite{huang2024taie,huang2025moye,gritti2022heapster,farrelly2023splits} and firmware layouts customized to the target hardware rather than a fixed executable standard~\cite{gustafson2023shimware,huang2024taie,cai2025coding,scharnowski2022fuzzware}.
Related settings are also described as bare-metal firmware, \ac{MCU} firmware, or \texttt{Type-3} embedded systems~\cite{wen2020firmxray,thomas2021cutting,scharnowski2023hoedur,wright2021challenges,zhou2023survey,fasano2021sok,van2024framed,feng2020p2im,kim2024hd}.
Our scope includes bare-metal and \ac{RTOS}-based firmware, even when the processor exposes separate code and data address spaces, but excludes \ac{GPOS} firmware such as embedded Linux, where functionality is typically distributed across multiple binaries and services.

\subsection{Stripped Firmware}
\label{sec:preliminaries:stripped_firmware}
We use \textit{stripped firmware} to denote firmware images that do not themselves provide the analysis-relevant metadata required to interpret their structure, including symbols, debug information, relocation records, or structural headers.
Prior work describes stripped firmware primarily through the absence of analysis-relevant information that would normally guide binary interpretation.
This includes missing symbols, function names, debug information, relocation information, or other auxiliary data that would otherwise identify code structure and program semantics~\cite{huang2024taie,cai2025coding,gritti2022heapster,gustafson2023shimware,scharnowski2022fuzzware}.
Some works describe related constraints on raw firmware analysis when the analyst cannot rely on source code, intermediate build artifacts, or vendor-provided layout information~\cite{huang2025moye,gritti2022heapster,farrelly2023splits,wen2020firmxray}.
Taken together, these descriptions reflect the common practical firmware-analysis scenario where access to firmware source code is the exception, images may be distributed as raw binaries with custom or no headers, and program information such as names and types may be entirely stripped~\cite{qasem2021automatic,balgavy2024firmline,wen2020firmxray}.

\subsection{Metadata Recovery in Stripped Monolithic Firmware}
\label{sec:preliminaries:metadata_recovery}
\begin{figure}[t!]
    \centering
    \resizebox{\columnwidth}{!}{%
        \begin{tikzpicture}[
            >={Stealth[length=3.4pt,width=4.2pt]},
            x=\columnwidth,
            y=10ex,
            box/.style={
                rounded corners=0.5ex,
                minimum width=.20,
                minimum height=2.8ex,
                align=center,
                draw=black
            },
            dep/.style={
                ->,
                line width=0.75pt
            },
            lbl/.style={
                font=\small\itshape,
                inner sep=1pt
            },
            hd/.style={
                font=\small\bfseries
            }
        ]
            \node[box, draw=color_bar4, fill=color_bar4!5, text=color_bar4] (metadata)   at (0, 0)       {Metadata};
            \node[box, draw=color_bar3, fill=color_bar3!5, text=color_bar3] (challenge)  at (0.25, 0)    {Challenge};
            \node[box, draw=color_bar3, fill=color_bar3!5, text=color_bar3] (approach)   at (0.50, 0)    {Approach};
            \node[box, draw=color_bar3, fill=color_bar3!5, text=color_bar3] (valid)      at (0.75, 0)    {Validation};
            \node[box, draw=color_bar2, fill=color_bar2!5, text=color_bar2] (prereq)     at (0.25,-.5)  {Prerequisites};

            \draw[dep] (metadata.east) -- node[lbl, above, yshift=2ex, align=center] {introduce\\\bcircle{a}} (challenge.west);
            \draw[dep] (challenge.east) -- node[lbl, above, yshift=2ex, align=center] {recover\\\bcircle{b}} (approach.west);
            \draw[dep] (approach.east) -- node[lbl, above, yshift=2ex, align=center] {substantiate\\\bcircle{d}} (valid.west);

            \draw[dep, <-, dashed] (metadata.south) |- node[lbl, left, xshift=-0.45ex, yshift=1ex] {\bcircle{e} supply} (prereq.west);
            \draw[dep, <-, dashed] (prereq.east) -| node[lbl, right, xshift=0.45ex, yshift=1ex] {\bcircle{c} depend} (approach.south);

        \end{tikzpicture}
    }

    \caption{Analytical dimensions and dependency of metadata recovery.}
    \label{fig:metadata_recovery}
\end{figure}
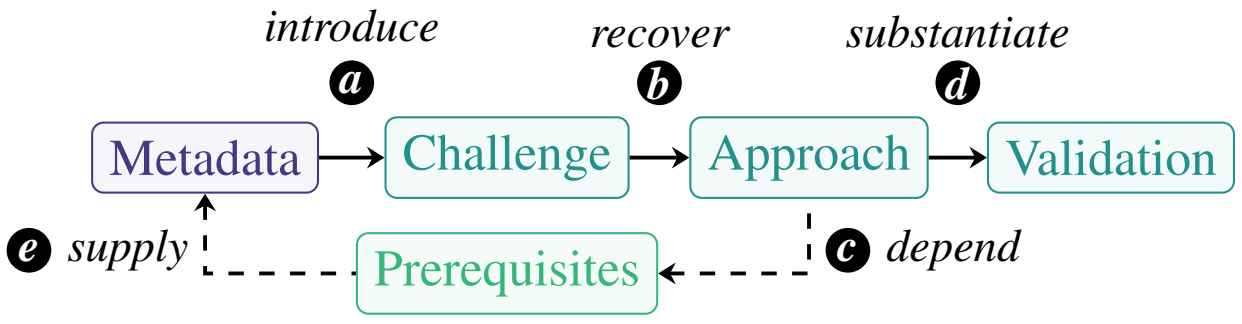
Meaningful analysis of stripped monolithic firmware requires metadata that is often unavailable in the firmware image.
We use the term \textit{metadata} to denote auxiliary information needed to correctly interpret the image, such as its base address, code and data regions, and function boundaries.
Without this information, firmware may be loaded incorrectly or misinterpreted by subsequent analyses.
Downstream analyses therefore require missing metadata to be recovered, assumed, or supplied externally before proceeding further.
Metadata recovery comprises a family of interdependent inference problems.
Some metadata can be inferred from target knowledge, such as the processor model, while other inferences depend on previously recovered program structure, such as a control-flow graph.
The available evidence also varies with compiler settings, the libraries included in the image, and the memory layout used at deployment.

For example, consider the image base address required to correctly interpret a stripped firmware image.
One analysis may receive this address through a configuration provided by an analyst, while another must infer it from structural evidence in the firmware image.
The latter inference may itself depend on additional information, such as function entries identified by a reverse-engineering backend.
Both analyses may successfully proceed to their downstream analysis objectives, although only one has attempted to recover the image base address.
Whether the inferred address is correct remains a separate question that requires checking the recovered result against independent evidence.

These alternatives motivate the dependency structure illustrated in~\autoref{fig:metadata_recovery}.
Missing metadata can introduce a \textit{challenge} (\bcircle{a}) addressed by a recovery \textit{approach} (\bcircle{b}), which may depend on further \textit{prerequisites} (\bcircle{c}) and is substantiated through \textit{validation} (\bcircle{d}).
Alternatively, the metadata may be supplied directly as a \textit{prerequisite} (\bcircle{e}).
We organize our systematization around these four dimensions to distinguish what an analysis takes as given, what it recovers, and what its evaluation establishes.

\section{Literature Collection and Analysis}
\label{sec:literature_collection}

Building on the analytical dimensions introduced above, we describe the construction of our literature corpus (\S\ref{sec:literature_collection:literature_collection}) and the method used to analyze it (\S\ref{sec:literature_collection:methodology}).

\subsection{Literature Collection}
\label{sec:literature_collection:literature_collection}

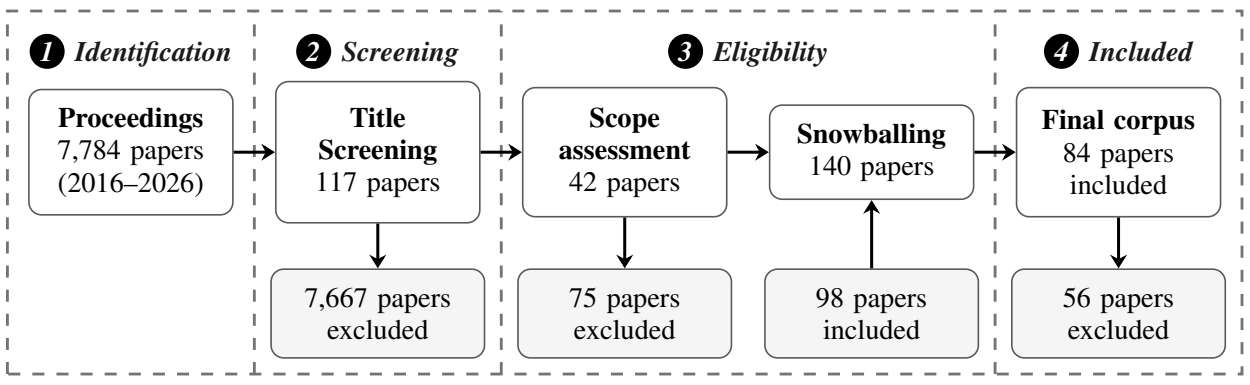
\begin{figure}[!t]
    \centering
    \resizebox{\columnwidth}{!}{%
        \begin{tikzpicture}[
            >={Stealth[length=3.4pt,width=4.2pt]},
            x=.0087\columnwidth,
            y=1em,
            main/.style={
                draw=black!65,
                fill=white,
                rounded corners=.7ex,
                minimum height=3.2em,
                inner xsep=.3em,
                inner ysep=.45em,
                align=center,
                font=\scriptsize,
                execute at begin node={\hyphenpenalty=10000\relax}
            },
            source/.style={
                main,
                text width=.19\columnwidth,
                minimum height=2.7em
            },
            screening/.style={
                main,
                text width=.19\columnwidth,
                minimum height=3.5em
            },
            eligibility/.style={
                main,
                text width=.19\columnwidth
            },
            included/.style={
                main,
                text width=.19\columnwidth
            },
            excl/.style={
                main,
                minimum height=2.2em,
                fill=black!4
            },
            screenexcl/.style={
                excl,
                text width=.20\columnwidth
            },
            eligibilityexcl/.style={
                excl,
                text width=.20\columnwidth
            },
            snowball/.style={
                main,
                text width=.19\columnwidth,
                minimum height=2.2em
            },
            phaselbl/.style={
                text=black!90,
                font=\scriptsize\itshape\bfseries
            },
            phase/.style={
                dashed,
                draw=black!55,
                line width=.7pt
            },
            connector/.style={
                line width=.75pt
            },
            flow/.style={
                ->,
                line width=.75pt
            }
        ]

            \def\xIdentification{15}
            \def\xScreeningSingle{45}
            \def\xScreeningLabel{45}
            \def\xSnowballing{105}
            \def\xScope{75}
            \def\xEligibility{90}
            \def\xIncluded{135}

            \def\yTop{9}
            \def\yBottom{0}

            \def\yLabel{8}

            \def\yUpper{5.5}
            \def\yMiddle{1.5}

            \draw[phase] (0,\yBottom) rectangle (150,\yTop);
            \draw[phase] (30,\yBottom) -- (30,\yTop);
            \draw[phase] (60,\yBottom) -- (60,\yTop);
            \draw[phase] (120,\yBottom) -- (120,\yTop);

            \node[phaselbl] at (\xIdentification,\yLabel)
                {\bcircle{1}\ Identification};

            \node[phaselbl] at (\xScreeningLabel,\yLabel)
                {\bcircle{2}\ Screening};

            \node[phaselbl] at (\xEligibility,\yLabel)
                {\bcircle{3}\ Eligibility};

            \node[phaselbl] at (\xIncluded,\yLabel)
                {\bcircle{4}\ Included};

            \node[source] (proceedings) at
                (\xIdentification,\yUpper)
                {\textbf{Proceedings}\\
                 7,784 papers\\
                 (2016--2026)};

            \node[screening] (screen_proceedings) at
                (\xScreeningSingle,\yUpper)
                {\textbf{Title Screening}\\
                 117 papers};

            \node[eligibilityexcl] (screening-excluded) at
                (\xScreeningSingle,\yMiddle)
                {7,667 papers excluded};

            \node[eligibility] (eligibility) at
                (\xScope,\yUpper)
                {\textbf{Scope assessment}\\
                 42 papers};

            \node[eligibilityexcl] (eligibility-excluded) at
                (\xScope,\yMiddle)
                {75 papers excluded};

            \node[snowball] (snowballing) at
                (\xSnowballing,\yUpper)
                {\textbf{Snowballing}\\
                 140 papers};

            \node[eligibilityexcl] (snowballing-included) at
                (\xSnowballing,\yMiddle)
                {98 papers included};

            \node[included] (included) at
                (\xIncluded,\yUpper)
                {\textbf{Final corpus}\\
                 84 papers included};

            \node[eligibilityexcl] (final-excluded) at
                (\xIncluded,\yMiddle)
                {56 papers excluded};

            \draw[flow]
                (proceedings.east) -- (screen_proceedings.west);

            \draw[flow]
                (screen_proceedings.south) -- (screening-excluded.north);

            \draw[flow]
                (screen_proceedings.east) -- (eligibility.west);

            \draw[flow]
                (eligibility.east) -- (snowballing.west);

            \draw[flow]
                (snowballing-included.north) -- (snowballing.south);

            \draw[flow]
                (eligibility.south) -- (eligibility-excluded.north);

            \draw[flow]
                (snowballing.east) -- (included.west);

            \draw[flow]
                (included.south) -- (final-excluded.north);

        \end{tikzpicture}
    }
    \caption{Literature identification and selection process.}
    \label{fig:literature_collection_prisma}
\end{figure}

Guided by the \texttt{PRISMA} statement~\cite{page2021prisma}, we combined proceedings scanning, manual screening, and iterative forward and backward snowballing~\cite{wohlin2014guidelines} to construct our literature corpus.
We summarize the individual steps in~\autoref{fig:literature_collection_prisma}.

\para{\bcircle{1} Identification.}
For the initial identification of seed papers, we collected all papers published between $2016$ and $2026$ at the four A* security venues\footnote{According to the \texttt{ICORE2026} rankings~\cite{core2026}.} (USENIX Security, NDSS, ACM CCS, and IEEE S\&P).
The resulting $7{,}784$ papers provided a starting point from which to identify relevant work and, through its citations, extend the search beyond the initial venues and publication years.

\para{\bcircle{2} Screening.}
We manually screened the titles of these papers for work on firmware analysis.
When a title alone left the relevance of a paper ambiguous, we considered its abstract or drew on its placement in the proceedings when the session or category made the subject unambiguous.
This screening retained $117$ papers for a closer examination of the firmware they addressed.

\para{\bcircle{3} Eligibility.}
To identify seed papers for snowballing, we first examined which of the $117$ candidates focused on the analysis of non-\ac{GPOS} firmware.
Using this broader criterion allowed us to follow related work even where a candidate's own applicability to stripped monolithic firmware had not yet been established.
This assessment excluded $75$ papers and left $42$ seeds from which we iteratively followed references to earlier work and citations from subsequent work~\cite{wohlin2014guidelines}.
Snowballing added $98$ papers, including work from other venues and work published prior to $2016$, bringing the total to $140$ papers for the final assessment.

\para{\bcircle{4} Included.}
For the final assessment, we examined what each paper established about the firmware it addressed and the analysis it performed.
First, the paper had to address monolithic firmware, either by name or through a description of the firmware image that met our definition (cf.~\S\ref{sec:preliminaries:monolithic_firmware}).
Second, the paper had to analyze the firmware image itself, which excluded work limited to source-code analysis or benchmark construction.
Third, we assessed whether the analysis applied to stripped firmware, where the image itself lacks the symbols, debug information, or other metadata needed to interpret it (cf.~\S\ref{sec:preliminaries:stripped_firmware}).
For each criterion, we supported a \textit{yes} or \textit{no} judgment with a quotation from the paper and recorded \textit{unclear} when the evidence was insufficient.

A paper may establish that it analyzes a monolithic firmware image while leaving open which metadata that image provides, particularly when the authors inherit their input assumptions from prior work.
Requiring strict evidence of stripping in every case would therefore exclude potentially relevant analyses solely because those assumptions remained implicit.
We consequently required a \textit{yes} for the first two criteria and accepted either a \textit{yes} or an \textit{unclear} for the third.
We excluded $56$ papers in the final assessment, leaving $84$ papers in the corpus.

\para{Threats to Completeness.}
Our resulting literature corpus may omit papers not captured by the selected proceedings and publication years, or not connected to the identified literature through citations.
The screening procedure may also miss papers whose relevance is not immediately apparent.
We mitigate these risks by combining proceedings scanning and iterative snowballing, which provide complementary but not exhaustive coverage.
The search and screening were conducted by the first author, introducing a potential risk of subjectivity in selection decisions.

\subsection{Analysis Method}
\label{sec:literature_collection:methodology}
We analyzed the obtained literature corpus using a three-stage qualitative analysis process that combines inductive and deductive steps.
In each stage, we extracted from the reviewed papers explicit statements relevant to the respective analytical objective and assigned descriptive labels to these quotes.

First, we conducted an inductive analysis of the corpus to identify recurring metadata, since existing challenge spaces from adjacent works do not match our scope~\cite{wright2021challenges}.
We labeled the extracted statements and iteratively consolidated related observations across papers to derive the preliminary analysis taxonomy used throughout our work.
Second, we used the resulting taxonomy together with the dependency structure introduced in~\S\ref{sec:preliminaries} to organize the literature through the four analytical dimensions of challenges, prerequisites, approaches, and validation.
Together, these first two stages establish a common set of metadata taxonomy and consistent basis for comparing what each paper assumes, recovers, and validates.
Third, we conducted a further inductive analysis within each dimension to identify recurring patterns and investigate differences in how papers address the same metadata.
As described in~\S\ref{sec:literature_collection:literature_collection}, we retained papers whose criteria for handling \textit{stripped firmware} remained unclear rather than inferring unreported assumptions about the firmware.
Our findings therefore characterize how metadata recovery is reported and handled across the selected literature, including where assumptions remain unclear.
These findings form the core of our field-level insights, open research challenges, and recommendations.

The first author conducted the literature analysis and all co-authors iteratively reviewed evidence, coding decisions, systematization, and resulting insights, resolving disagreements collectively.

\section{Handling Firmware Metadata}
\label{sec:challenges}
As outlined in~\S\ref{sec:preliminaries}, metadata may either be recovered through a dedicated analysis step or supplied as a prerequisite.
Consequently, analyses relying on the same metadata do not necessarily take responsibility for recovering it.
To distinguish these cases, we first derive a common taxonomy of metadata classes from our literature corpus (\S\ref{sec:challenges:taxonomy}).
We then examine how metadata recovery is positioned relative to the main contribution of each paper (\S\ref{sec:challenges:patterns}) and characterize how the identified metadata are handled across the literature (\S\ref{sec:challenges:cross_methodology} and \S\ref{sec:challenges:sources}).

\subsection{Metadata Taxonomy}
\label{sec:challenges:taxonomy}

Our literature analysis identifies eight classes of metadata handled across the literature corpus.
We group these metadata into three overarching categories: (i) \textit{Address Space}, (ii) \textit{Firmware Disassembly}, and (iii) \textit{Context Analysis}.
For each metadata class, we introduce a shorthand notation used throughout the paper.

\subsubsection{Address Space}
\label{sec:challenges:taxonomy:address_space}
Address-space metadata determines where the firmware image and its surrounding memory regions are located at runtime.
While conventional executable formats commonly encode loading information, stripped monolithic firmware is often available as a raw image whose placement depends on the target \ac{MCU}, memory configuration, and memory-mapped peripherals.
Analysts must therefore recover both the image placement and the runtime memory organization required for static and dynamic analysis.

\para{BA -- Image Base Address:}
\label{tax:ba}
The image base address specifies where the firmware image is mapped in the device's memory space at runtime.
An incorrect base invalidates absolute references, including function pointers, data pointers, and vector-table entries.

\para{MM -- Runtime Memory Map:}
\label{tax:mm}
The runtime memory map describes how the \ac{MCU} address space is organized at runtime, including the location, size, and permissions of regions such as flash, RAM, and MMIO.
An inaccurate map causes invalid accesses or incorrect modeling of the execution environment during emulation and re-hosting.

\subsubsection{Firmware Disassembly}
\label{sec:challenges:taxonomy:firmware_disassembly}
Firmware disassembly transforms the raw image into instructions and structural program representations.
Although disassembly is a general binary-analysis problem, stripped monolithic firmware often lacks section and symbol information while interleaving instructions with literal pools, jump tables, and other data.
Architecture-specific conventions, compiler output, and optimization further affect the recovery of code regions, function boundaries, and control flow.

\para{ISA -- Instruction Set Architecture:}
\label{tax:isa}
The instruction set architecture determines how bytes are disassembled. Using the wrong architecture, for example, decoding \texttt{A32} instructions as \texttt{T32} (Thumb), can affect disassembly quality because the architectures support overlapping sets of instructions.

\para{CDS -- Code and Data Separation:}
\label{tax:cds}
Code and data separation maps bytes or memory regions in the firmware image to either \textit{code} or \textit{data}.
\textit{Coarse} separation distinguishes code and data regions, while \textit{fine} separation identifies inline data interleaved with instructions, such as literal pools and jump tables.
Incorrect separation causes data to be disassembled as instructions or valid code to be omitted.

\para{FB -- Function Boundaries:}
\label{tax:fb}
Function boundaries identify function entries and exits.
Incorrect boundaries undermine function-level analyses, such as function matching, call-graph construction, and semantic classification.

\para{CFG -- Control Flow Graph:}
\label{tax:cfg}
A \ac{CFG} represents basic blocks and their control-flow edges.
Missing or spurious edges distort reachability and analyses that depend on feasible execution paths.

\subsubsection{Context Analysis}
\label{sec:challenges:taxonomy:context_analysis}
Context analysis recovers the meaning and role of code and data in stripped firmware.
Semantic recovery is established in malware and general binary analysis~\cite{sharif2008eureka,moser2007limits,haq2021survey,he2018debin,zhang2021osprey,jacobson2011labeling}, but monolithic firmware presents distinct challenges.
Application logic, \acp{BSP}, vendor \acp{SDK}, libraries, \acp{HAL}, and potentially an \ac{RTOS} share one image, while their semantics depend on \ac{MMIO}, interrupts, and hardware interactions.
Recovering this context supports taint-analysis source/sink identification and \ac{HAL} function selection for emulation and \ac{fuzzing}~\cite{seidel2023forming,clements2020halucinator,gritti2022heapster,chen2022sfuzz,gustafson2023shimware}.

\para{CC -- Code Context:}
\label{tax:cc}
Code context identifies what functionality is present in the firmware and where it is implemented.
At the system level, it identifies components such as an \ac{RTOS}, third-party libraries, or \acp{SDK}.
At the function level, it assigns roles such as memory management or \ac{HAL} abstractions.
Incorrect context impairs the identification of emulation hooks, sources, and sinks.

\para{DC -- Data Context:}
\label{tax:dc}
Data context assigns structured meaning to firmware data, including configuration values, layouts, global state, and initialization artifacts, and may link these data to the functions that access them.
Incorrect data context leads to inaccurate state modeling and undermines analyses such as peripheral-configuration recovery, \ac{RTOS} task reconstruction, and inter-procedural data flow.

Knowing that two analyses use function boundaries still leaves open which analysis identifies those boundaries and which receives them as an input for downstream analysis.
We therefore examine the role of metadata recovery relative to each paper's main contribution and determine the different handling patterns of metadata next.

\subsection{Metadata Handling Patterns}
\label{sec:challenges:patterns}

Beyond identifying the addressed metadata, we next examine its role within the overall firmware analysis process relative to each paper's main contribution.
From this analysis, we identify three recurring handling patterns: (i) \textit{metadata-centric recovery}, (ii) \textit{system-embedded recovery}, and (iii) \textit{assumed / outsourced provisioning}.

\para{\mpattern{M} -- Metadata-Centric Recovery:}
Metadata recovery is treated as a first-class objective (e.g., separating code from data or recovering control flow)~\cite{friebertshauser2021polypyus,huang2024taie,van2024framed,huang2025moye,cai2025coding,tsang2024ffxe}.
The metadata artifact itself is the primary object of analysis, enabling recovery performance to be evaluated in isolation and, where applicable, its contribution to downstream analysis to be addressed through ablation studies.
Some works focus entirely on recovering a specific metadata artifact.
For example, \texttt{TaiE}~\cite{huang2024taie} targets function boundary recovery, and \texttt{FFXE}~\cite{tsang2024ffxe} focuses on reconstructing control-flow graphs.

\para{\mpattern{E} -- System-Embedded Recovery:}
Metadata recovery appears as an enabling component of a broader analysis pipeline rather than as a standalone contribution (e.g., recovering the image base address to reliably disassemble the firmware image)~\cite{wen2020firmxray,sivakumaran2021argxtract,balgavy2024firmline,xin2024firmporter,clements2020halucinator,thomas2021cutting,xie2022rtosextracter,chen2022sfuzz}.
In these works, metadata recovery serves as an enabling step rather than the primary analysis objective.
Validation of the recovery can be absorbed into downstream success, obscuring both isolated recovery performance and its contribution to the overall result.
This can create evaluation gaps, making it unclear how much individual recovery steps contribute to the overall analysis or whether they become downstream bottlenecks.
For example, \texttt{FirmXRay}~\cite{wen2020firmxray} uses function-boundary recovery as part of its image-base inference step, but does not validate the recovered boundaries in isolation.

\para{\mpattern{A} -- Assumed / Outsourced Provisioning:}
Metadata provision is delegated through assumptions, prerequisites, analyst input, documentation, or third-party frameworks (e.g., through datasheets, configurations, or reverse engineering frameworks)~\cite{cao2020device,scharnowski2022fuzzware,seidel2023forming,kim2024hd,scharnowski2023hoedur}.
This enables a focus on higher-level analysis, but shifts the burden of correctness to externally supplied metadata whose reliability is inherited rather than demonstrated within the work itself.

\subsection{Metadata Recovery Focus}
\label{sec:challenges:cross_methodology}
\begin{figure}[!t]
    \centering
    \pgfplotstableread[col sep=comma]{data/handling_patterns_by_analysis.csv}\handlingpatternsdata
    \begin{tikzpicture}
        \begin{axis}[
            scale only axis,
            width=\dimexpr\columnwidth-30pt\relax,
            height=1.25cm,
            ybar=2pt,
            bar width=12pt,
            ymin=0, ymax=30,
            ytick distance=10,
            ylabel={\# Papers},
            ylabel near ticks,
            ylabel style={font=\scriptsize, inner sep=0pt},
            yticklabel style={font=\scriptsize, inner sep=1pt},
            symbolic x coords={Static,Dynamic,Hybrid},
            xtick=data,
            xticklabel style={font=\footnotesize},
            xticklabels={\textsc{Static}, \textsc{Dynamic}, \textsc{Hybrid}},
            enlarge x limits=0.28,
            axis lines*=left,
            axis line style={line width=.4pt},
            axis on top=true,
            tick align=outside,
            major tick length=2pt,
            xtick style={draw=none},
            clip=false,
            nodes near coords,
            nodes near coords style={
                font=\scriptsize, text=black, anchor=south, yshift=1pt,
                /pgf/number format/fixed,
                /pgf/number format/precision=0
            },
            legend columns=3,
            legend image code/.code={
                \draw[#1] (0cm,-0.04cm) rectangle (0.18cm,0.08cm);
            },
            legend style={
                at={(0.5,1.04)}, anchor=south,
                draw=none, font=\scriptsize,
                inner sep=0pt, cells={anchor=west},
                /tikz/every even column/.append style={column sep=3pt},
            },
        ]
            \addplot[fill=color_bar2, draw=color_bar2]
                table[x=Analysis, y=MetadataCentric] {\handlingpatternsdata};
            \addlegendentry{Metadata-Centric}

            \addplot[fill=color_bar3, draw=color_bar3]
                table[x=Analysis, y=SystemEmbedded] {\handlingpatternsdata};
            \addlegendentry{System-Embedded}

            \addplot[fill=color_bar4, draw=color_bar4]
                table[x=Analysis, y=AssumedOutsourced] {\handlingpatternsdata};
            \addlegendentry{Assumed/Outsourced}
        \end{axis}
    \end{tikzpicture}
    \caption{Handling patterns by analysis methodology.}
    \label{fig:handling_patterns:analysis}
\end{figure}
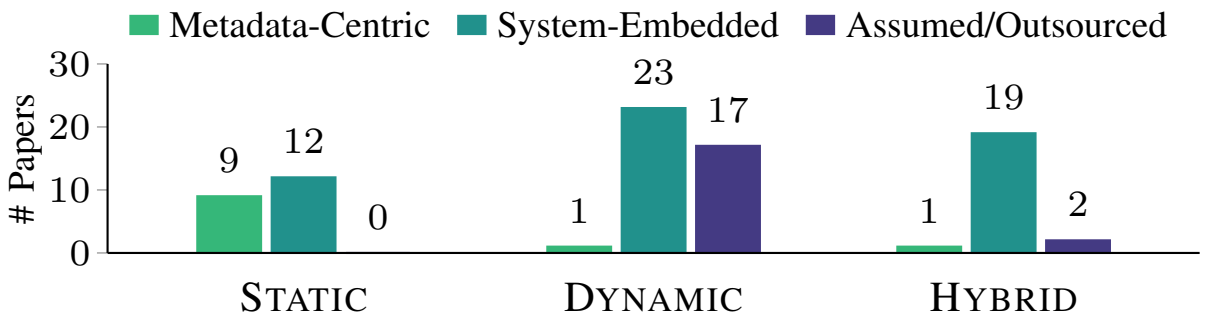
Firmware analysis follows three principal methodologies: \textit{static analysis} reasons about the firmware without executing it (but may interpret selected instructions in isolation), \textit{dynamic analysis}  reasons about the firmware through observations of its execution, and \textit{hybrid analysis} combines both.
For instance, we classify \texttt{argXtract}~\cite{sivakumaran2021argxtract} as static because its pattern matching interprets candidate functions with prescribed register and memory inputs to infer their effects.
Beyond determining how firmware is analyzed, the choice of methodology  shapes which metadata must be explicitly recovered or supplied to enable the analysis.
\autoref{tab:literature_categorization} groups all $84$ papers by their methodology and shows the distribution across handling patterns and metadata classes.
We count papers addressing a metadata class if we identified a challenge, a prerequisite, a recovery approach, or validation for that class.

For the metadata handling patterns we summarize the distribution across analysis methodologies in~\autoref{fig:handling_patterns:analysis}.
We observe that, regardless of the analysis methodology, recovering metadata as a system-embedded step is the most frequent handling pattern across our literature corpus.
Yet, static approaches account for the most metadata-centric works while dynamic works delegate metadata recovery through assumptions or outsourcing the most.
One interesting outlier is represented by \texttt{FFXE}~\cite{tsang2024ffxe}, which employs a dynamic approach to recover the \ac{CFG} of a firmware image by enforcing execution to reach as many basic blocks as possible.
System-embedded recovery remains the most frequent handling pattern both in the full corpus ($54$ out of $84$ papers) and among the $57$ papers for which we could confirm that the firmware was stripped ($42$ out of $57$).
The portion of papers classified as assumed / outsourced falls from $23\%$ ($19$ of $84$) to $9\%$ ($5$ of $57$) under this restriction because $14$ of the $19$ papers in that category leave stripping status as unclear.

The distribution of metadata handling patterns partly reflects the requirements of each analysis methodology.
Static analyses rely on reconstructed program structure, where function identification may itself be the primary contribution~\cite{huang2025moye,huang2024taie,friebertshauser2021polypyus} or serve as an enabling step for downstream analysis~\cite{wen2020firmxray,sivakumaran2021argxtract}.
Conversely, dynamic analyses can execute firmware without explicitly recovering all function boundaries or separating code from data.
However, emulation-based analyses such as re-hosting and fuzzing require a runtime memory map~\cite{johnson2021jetset,scharnowski2023hoedur,mera2021dice} and peripheral information~\cite{scharnowski2022fuzzware,feng2020p2im}.
When supplied by an analyst or framework, these metadata become prerequisites that allow the study to focus on its downstream analysis objective.

\insight[ins:handlingpattern]{%
    Papers pursuing the same downstream objective can solve different parts of the metadata recovery problem.
    Comparing their contributions requires identifying which metadata each workflow takes as given, which is inferred, and whether that inference is the main contribution or a step in a broader analysis.
}
\begin{table*}[!h]
    \centering
    \caption{
        Literature corpus across handling patterns, metadata classes, and analytical dimensions. \\
        \SCIRCLE: recorded assignment. \SCircle: no recorded assignment.
    }
    \label{tab:literature_categorization}

    \resizebox{\textwidth}{!}{%
\begin{tabular}{
            | c l | c | c |
            C | C | C | C |
            C | C |
            C | C |
        }

            \cline{5-36}
            \multicolumn{4}{c|}{} &
                \multicolumn{16}{c|}{\textbf{Firmware Disassembly}} &
                \multicolumn{8}{c|}{\textbf{Address Space}} &
                \multicolumn{8}{c|}{\textbf{Context Analysis}} \\
            \cline{5-36}

            \multicolumn{4}{c|}{} &
                \multicolumn{4}{c|}{\textbf{ISA}} &
                \multicolumn{4}{c|}{\textbf{CDS}} &
                \multicolumn{4}{c|}{\textbf{FB}} &
                \multicolumn{4}{c|}{\textbf{CFG}} &
                \multicolumn{4}{c|}{\textbf{BA}} &
                \multicolumn{4}{c|}{\textbf{MM}} &
                \multicolumn{4}{c|}{\textbf{CC}} &
                \multicolumn{4}{c|}{\textbf{DC}} \\
            \hline

            &
                \textbf{Literature} &
                \textbf{Year} &
                \textbf{Pattern} &
                \textbf{C} & \textbf{P} & \textbf{A} & \textbf{V} &
                \textbf{C} & \textbf{P} & \textbf{A} & \textbf{V} &
                \textbf{C} & \textbf{P} & \textbf{A} & \textbf{V} &
                \textbf{C} & \textbf{P} & \textbf{A} & \textbf{V} &
                \textbf{C} & \textbf{P} & \textbf{A} & \textbf{V} &
                \textbf{C} & \textbf{P} & \textbf{A} & \textbf{V} &
                \textbf{C} & \textbf{P} & \textbf{A} & \textbf{V} &
                \textbf{C} & \textbf{P} & \textbf{A} & \textbf{V} \\
\end{tabular}%
    }
\end{table*}

\subsection{Supplied and Recovered Metadata}
\label{sec:challenges:sources}
The handling patterns in~\autoref{fig:handling_patterns:analysis} classify papers according to the role of metadata recovery within their broader analysis.
However, individual metadata classes can be handled differently within the same paper.
For example, \texttt{HEAPSTER}~\cite{gritti2022heapster} obtains function boundaries (\taxref{fb}) from \texttt{angr}~\cite{shoshitaishvili2016sok} and then identifies which functions implement allocation and de-allocation (\taxref{cc}).
We therefore record function boundaries as a ~\mbox{\textcolor{color_bar4}{\textbf{prerequisite}}} and denote code context as a recovery~\mbox{\textcolor{color_bar3}{\textbf{approach}}}.
This distinction motivates studying prerequisites and recovery approaches separately for each metadata class.

\begin{figure}[!tp]
    \centering
    \small
    \begin{tikzpicture}
        \begin{axis}[
            width=\columnwidth,
            height=3cm,
            ybar=0pt,
            bar width=9pt,
            ymin=0,
            ymax=50,
            ylabel style={align=center, inner sep=0pt},
            ylabel={\footnotesize\# Assignments},
            ylabel shift=2pt,
            ytick distance=10,
            xmin=0.25, xmax=8.75,
            xtick={1,2,3,4,5,6,7,8},
            xticklabels={
                {\taxref{isa}},
                {\taxref{cds}},
                {\taxref{fb}},
                {\taxref{cfg}},
                {\taxref{ba}},
                {\taxref{mm}},
                {\taxref{cc}},
                {\taxref{dc}}
            },
            xticklabel style={anchor=north},
            axis lines*=left,
            axis line style={-Latex},
            axis on top=true,
            clip=false,
            legend columns=2,
            legend image code/.code={
                \draw[#1] (0cm,-0.08cm) rectangle (0.30cm,0.14cm);
            },
            legend style={
                at={(0.125,1.5)},
                anchor=north west,
                draw=none,
                inner xsep=2pt,
                inner ysep=1pt,
                cells={anchor=west},
                nodes={inner ysep=1pt},
                /tikz/every even column/.append style={column sep=0.15cm},
            },
            nodes near coords,
            every node near coord/.append style={
                text=black,
                anchor=south,
                font=\scriptsize,
                yshift=1pt,
                /pgf/number format/fixed
            }
        ]
            \addplot+[
                fill=color_bar4,
                draw=color_bar4,
            ] table[
                col sep=comma,
                x=X,
                y=Prerequisites,
                meta=Prerequisites
            ] {data/challenge_landscape.csv};
            \addlegendentry{Prerequisites}

            \addplot+[
                fill=color_bar3,
                draw=color_bar3,
            ] table[
                col sep=comma,
                x=X,
                y=Approaches,
                meta=Approaches
            ] {data/challenge_landscape.csv};

            \addlegendentry{Approaches}

            \draw[line width=.4pt]
                (rel axis cs:0.032,-0.30) -- (rel axis cs:0.032,-0.45)
                -- (rel axis cs:0.500,-0.45) -- (rel axis cs:0.500,-0.30);
            \node[anchor=north,font=\scriptsize,align=center]
                at (rel axis cs:0.265,-0.43) {Firmware\\Disassembly};

            \draw[line width=.4pt]
                (rel axis cs:0.508,-0.30) -- (rel axis cs:0.508,-0.45)
                -- (rel axis cs:0.738,-0.45) -- (rel axis cs:0.738,-0.30);
            \node[anchor=north,font=\scriptsize,align=center]
                at (rel axis cs:0.618,-0.43) {Address\\Space};

            \draw[line width=.4pt]
                (rel axis cs:0.746,-0.30) -- (rel axis cs:0.746,-0.45)
                -- (rel axis cs:0.968,-0.45) -- (rel axis cs:0.968,-0.30);
            \node[anchor=north,font=\scriptsize,align=center]
                at (rel axis cs:0.853,-0.43) {Context\\Analysis};
        \end{axis}
    \end{tikzpicture}
    \caption{\textcolor{color_bar4}{\textbf{Prerequisite}} and \textcolor{color_bar3}{\textbf{approach}} assignments by metadata class.}
    \label{fig:challenges:prerequisite_approaches}
\end{figure}
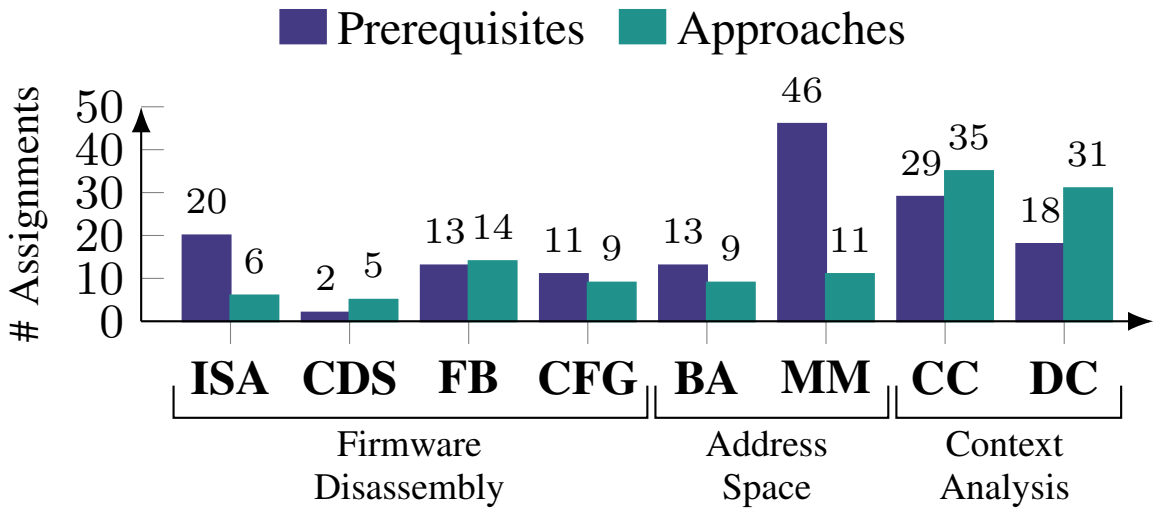

\autoref{fig:challenges:prerequisite_approaches} shows, for each metadata class, how many papers require it as a~\mbox{\textcolor{color_bar4}{\textbf{prerequisite}}} and how many describe an~\mbox{\textcolor{color_bar3}{\textbf{approach}}} for recovering it.\footnote{For a given metadata class, a paper is counted once in each applicable bar and may contribute to both.}
Papers more often require the ISA and runtime memory map as input.
Conversely, for both code and data context, the pattern reverses, with more papers introducing a dedicated recovery approach than requiring the metadata as a prerequisite.
Across the remaining disassembly classes, we find a more even distribution of the metadata recovery role.

The distribution reflects \textit{where} the considered papers place responsibility for metadata recovery.
Assessing how difficult a given class of metadata is to recover, or how reliably existing approaches recover it, requires separate evidence.
Two analyses can depend on the same metadata even when one derives it within the proposed method and the other requires it as a prerequisite.
For example, \texttt{BootStomp}~\cite{redini2017bootstomp} starts its taint-sink analysis from function boundaries already identified in the binary.
Among methods that identify function boundaries themselves, \texttt{Moye}~\cite{huang2025moye} and \texttt{TaiE}~\cite{huang2024taie} make function identification their primary objective.
\texttt{FirmXRay}~\cite{wen2020firmxray} uses candidate function starts as one source of evidence for inferring the firmware image base address.
Hence, its analysis can therefore select the correct base even when it misses some functions.
While~\autoref{fig:challenges:prerequisite_approaches} identifies which metadata are required as a prerequisite, it does not establish where these prerequisites originate or whether they would be available for a different firmware image.
We examine these conditions in~\S\ref{sec:prerequisites} before outlining the evidence used by recovery approaches in~\S\ref{sec:approaches}.

\insight[ins:challenge]{
    Papers that rely on the same metadata do not necessarily solve the same recovery problem.
    Some take the metadata as given, while others recover it as their main objective or as part of a larger analysis.
    Ignoring these differences can lead to attributing capabilities to methods that rely on supplied metadata or mistaking downstream success for correct metadata recovery.
}

\section{Metadata Provisioning as a Prerequisite}
\label{sec:prerequisites}
In the previous section, we showed that metadata may either be recovered or supplied as a prerequisite to firmware analysis.
However, a prerequisite available for one firmware image may not necessarily be available for another.
To understand these dependencies, we classify metadata provisioning along three characteristics: the pipeline stage at which metadata is required, the provisioning type of the metadata, and its source, which describes whether the required information is assumed to be available, collected, created, or left unspecified.

\subsection{Provisioning Classification}
\label{sec:prerequisites:classification}
A prerequisite provisioned for one firmware image may have to be derived freshly for another.
For example, a configuration can supply the memory map needed for setting up an emulator while leaving open how an analyst would determine the address ranges for a different device.
Consequently, distinguishing how a piece of provisioned metadata enters the analysis pipeline from how the work obtains the metadata helps to identify the work involved in adapting the setup to another firmware target.

\subsubsection{Pipeline Stage}
\label{sec:prerequisites:classification:stage}
Even when metadata is provisioned as a prerequisite, it can enter the analysis pipeline at different stages.
In the following, we introduce the identified stages across the analyzed literature corpus.
\highlight{Preliminary Analysis}
denotes the stage where metadata recovery happens and the firmware is loaded into the analysis engine or framework, as in \texttt{FirmXRay}~\cite{wen2020firmxray}, which requires vendor \ac{SDK} knowledge to recognize Bluetooth configuration calls and locate the data passed to them, or \texttt{FANDEMIC}~\cite{tsang2022fandemic}, which uses \texttt{Ghidra}~\cite{ghidra2025} to perform an initial analysis pass and deploys further analyses on top of the result.
For \highlight{Analysis Setup},
the underlying analysis framework or tool that performs the firmware analysis is set up and configured using the provisioned metadata~\cite{hernandez2017firmusb,ruge2020frankenstein,clements2020halucinator,tsang2022fandemic,hernandez2022firmwire,kim2023basecomp,lei2025flexemu}.
Conversely, for \highlight{Emulator Setup},
when the analysis uses rehosting~\cite{scharnowski2025gdma, bley2025protocol,bashir2026boardrunner,johnson2021jetset} or fuzzing~\cite{scharnowski2022fuzzware,scharnowski2023hoedur,farrelly2026dyma,farrelly2023ember,kim2024hd,wang2026mtfuzz}, it requires an emulation environment that can load the firmware image into memory and faithfully execute the image. 
Finally, during \highlight{Downstream Analysis}
the analysis of the firmware already starts and the approach that performs the analysis may rely on some provisioned metadata or an oracle,.
For instance, \texttt{BootStomp}~\cite{redini2017bootstomp} utilizes \texttt{IDA Pro}~\cite{idapro2025} to perform sink-and-seed identification.

\subsubsection{Provisioning Type}
\label{sec:prerequisites:classification:type}
We identified four ways metadata enters the analysis pipeline as a prerequisite.
Each type impacts downstream analysis in different ways, but their commonality is that if the metadata is not provided, the analysis cannot start or produce an expected output.
\highlight{External Tooling} denotes that the provisioning of metadata is externalized to a third-party tool or previous approaches that effectively target the recovery of that specific metadata, without explicitly considering it as part of the paper's contribution or as part of the analysis pipeline.
For instance, a paper can use tools such as \texttt{angr}~\cite{shoshitaishvili2016sok} or \texttt{Ghidra}~\cite{ghidra2025} to load the firmware image and perform an initial analysis, or relying on existing literature to recover the metadata.
Provisioning through a \highlight{Reference Corpus}
allows analysts to infer the necessary metadata information that can be mapped to the target firmware image~\cite{friebertshauser2021polypyus,van2024framed}.
\highlight{Vendor Resources} are another source of metadata, in particular datasheets, \acp{SDK}, and \acp{BSP}.
If the firmware matches known and accessible vendor resources, they can be used to supply missing metadata information, instead of directly extracting it from the firmware.
\highlight{Target Knowledge} 
primarily assumes knowledge of the target device and the availability of configurations that allow the firmware image to be loaded correctly.
These configurations can already include the metadata necessary to process the firmware image, for instance, the memory ranges or image base address.

\subsubsection{Prerequisite Source}
\label{sec:prerequisites:classification:source}
After establishing the stages and types, we assessed where the prerequisites came from.
Here, we confirmed four different sources of provisioned metadata.
\highlight{Provisioned}
metadata is assumed to be known or accessible during the analysis as a form of prerequisite to the analysis itself.
For example, \texttt{baseSpec}~\cite{kim2021basespec} uses cellular protocol specifications whereas \texttt{DICE}~\cite{mera2021dice} uses device datasheets when available and falls back to architecture-wide memory ranges otherwise.
In the \highlight{Collected} category, analysts obtain metadata from \acp{SDK}~\cite{lei2024friend,clements2020halucinator,xie2022rtosextracter} or from reference corpora used for analysis (e.g., binary or signature matching)~\cite{friebertshauser2021polypyus,xie2022rtosextracter,van2024framed,xin2024firmporter}, or they derive it from specifications~\cite{zhu2019fiot,zhao2022large}.
Besides provisioning or collecting metadata, it is possible for metadata to be \highlight{Created} in the form of a loader~\cite{hernandez2022firmwire}, harness~\cite{seidel2023forming,zuo2026firmvenom}, a database~\cite{zhao2022large}, or pre-compiled images~\cite{xin2024firmporter,xie2022rtosextracter}.
Finally, there are works that keep the origin of the metadata \highlight{Unspecified} and state that it must be supplied without explaining where to obtain it~\cite{farrelly2026dyma,farrelly2023ember,zhu2019fiot,wang2026mtfuzz,farrelly2023splits,hwang2021toward,wang2023value,thomas2021cutting}.

\subsection{Provisioning Landscape}
\label{sec:prerequisites:landscape}

The provisioning landscape reveals that knowing which metadata an analysis requires does not necessarily establish how an analyst would obtain it for another firmware image.
This is particular eviden for runtime memory maps, where target knowledge is the moest frequent provisioning type ($30$ papers), yet $11$ papers leave the source of the required map unspecified.
Although a supplied configuration may allow an analyst to reproduce an analysis on the same device, applying it to another target still requires determining the relevant memory ranges and establishing whether the necessary target information is available.
As summarized in~\autoref{tab:analysis:prereq_characteristics}, this distinction extends across the eight metadata classes, where \textit{Provisioned} is the most frequent prerequisite source.

For function boundaries and \acp{CFG}, preliminary analysis is the most frequent stage, and external tooling appears most as the provisioning type ($11$ papers for each metadata class).
When a function is not recovered during the disassembly phase, it can become absent from the candidates passed to a binary comparison for precise functionality identification~\cite{friebertshauser2021polypyus}.
Consequently, an apparent difference in matching performance can thus originate in the metadata supplied to the matcher.
The choice of backend can therefore affect which functions a downstream analysis method gets to examine (we emphasize this in~\S\ref{sec:discussion:current:assumptions}).

Target knowledge is the most frequent provisioning type for both the \ac{ISA} and runtime memory map.
However, the stages at which these metadata are required differ substantially.
The ISA most frequently enters during analysis setup to configure the reverse-engineering backend, whereas the runtime memory map primarily enters during emulator setup.
For example, \texttt{Fuzzware}~\cite{scharnowski2022fuzzware} takes RAM ranges and the board \ac{MMIO} region as inputs to its peripheral modeling in the form of a configuration provided by the analyst.

Finally, for code context, $7$ papers use a reference corpus to supply the metadata.
Here, its coverage affects what a negative result establishes.
A framework present in the firmware can go unrecognized if the reference corpus omits it~\cite{friebertshauser2021polypyus,clements2020halucinator}, or if the image contains too few distinctive strings for a string-based matcher~\cite{van2024framed}.
Interpreting a failed match therefore requires knowing both what the corpus covers and what evidence the firmware retains.

\insight[ins:prerequisites]{%
    Methods tested on the same firmware image may still face different recovery tasks because they start with different metadata.
    Ignoring these differences can lead to attributing differences in results to the methods alone and overlooking the work needed to obtain the same metadata for a new firmware image.
}

\begin{table}[!tb]
    \centering
    \caption{Metadata prerequisites by pipeline stage, provisioning type, and source.}
    \label{tab:analysis:prereq_characteristics}

    \small
    \setlength{\tabcolsep}{2pt}
    \resizebox{\columnwidth}{!}{%
        \begin{tabular}{
            |
            c l |
            c c c c |
            c c |
            c c
            |
        }
            \hline

            & \textbf{Characteristic}
                & \taxref{isa}
                & \taxref{cds}
                & \taxref{fb}
                & \taxref{cfg}
                & \taxref{ba}
                & \taxref{mm}
                & \taxref{cc}
                & \taxref{dc} \\

            \hline

            \rowcolor{lightrow}
            & Preliminary Analysis & 1 & \cellhighlight{1} & \cellhighlight{9} & \cellhighlight{7} & 2 & 2 & 8 & \cellhighlight{5} \\
            & Analysis Setup & \cellhighlight{13} & \cellhighlight{1} & 3 & 1 & 5 & 17 & \cellhighlight{15} & \cellhighlight{5} \\
            \rowcolor{lightrow}
            & Emulator Setup & 7 & \textcolor{gray}{--} & \textcolor{gray}{--} & \textcolor{gray}{--} & \cellhighlight{6} & \cellhighlight{26} & 3 & \cellhighlight{5} \\
            \multirow{-4}{*}{\rotatebox[origin=c]{90}{\textbf{Stage}}} & Downstream Analysis & \textcolor{gray}{--} & \textcolor{gray}{--} & 1 & 4 & \textcolor{gray}{--} & 1 & 4 & 3 \\
            \hline

            \rowcolor{lightrow}
            & External Tooling & 3 & \cellhighlight{2} & \cellhighlight{11} & \cellhighlight{11} & 5 & 3 & 6 & 3 \\
            & Reference Corpus & \textcolor{gray}{--} & \textcolor{gray}{--} & 2 & \textcolor{gray}{--} & \textcolor{gray}{--} & 1 & 7 & 4 \\
            \rowcolor{lightrow}
            & Vendor Resources & 7 & \textcolor{gray}{--} & \textcolor{gray}{--} & \textcolor{gray}{--} & 1 & 14 & 8 & \cellhighlight{9} \\
            \multirow{-4}{*}{\rotatebox[origin=c]{90}{\textbf{Type}}} & Target Knowledge & \cellhighlight{12} & \textcolor{gray}{--} & \textcolor{gray}{--} & 1 & \cellhighlight{7} & \cellhighlight{30} & \cellhighlight{11} & 4 \\
            \hline

            \rowcolor{lightrow}
            & Provisioned & \cellhighlight{15} & \cellhighlight{2} & \cellhighlight{11} & \cellhighlight{11} & \cellhighlight{9} & \cellhighlight{31} & \cellhighlight{20} & \cellhighlight{14} \\
            & Collected & 1 & \textcolor{gray}{--} & 1 & 1 & 1 & 3 & 6 & 2 \\
            \rowcolor{lightrow}
            & Created & 1 & \textcolor{gray}{--} & \textcolor{gray}{--} & \textcolor{gray}{--} & 2 & 1 & 4 & 2 \\
            \multirow{-4}{*}{\rotatebox[origin=c]{90}{\textbf{Source}}} & Unspecified & 3 & \textcolor{gray}{--} & 1 & \textcolor{gray}{--} & 1 & 11 & 1 & \textcolor{gray}{--} \\

            \hline
        \end{tabular}
    }
\end{table}

\section{Metadata Recovery Approaches}
\label{sec:approaches}
In the previous section, we examined how metadata is supplied as a prerequisite to firmware analysis.
However, even when these prerequisites are available, recovering missing metadata requires evidence that distinguishes between possible interpretations of a firmware image.
For example, function boundary recovery may rely on recognizable instruction patterns whose presence can vary with compiler settings.
Consequently, whether a recovery approach transfers to a new firmware depends on whether the evidence supporting its inference remains applicable.
We therefore examine recovery approaches through \textit{recovery anchors}, describing the evidence on which metadata inference depends, rather than classifying approaches by their implementation mechanisms.
This provides a common ground for comparing recovery approaches and identifying which firmware properties matter when evaluating their transfer to new targets.

\subsection{Recovery Approach Classification}
\label{sec:approaches:recovery_classification}

\subsubsection{Recovery Anchors}
\label{sec:approaches:recovery_classification:anchors}
Recovery approaches in the literature differ not only in how they are implemented but also in what kind of evidence makes inference possible.
Across our corpus, this evidence falls into four recurring recovery anchors: \textit{image structure}, \textit{program structure}, \textit{semantics}, and \textit{external references}.

\highlight{Image Structure} includes information that can be directly extracted and derived from the firmware image alone, focusing on the actual bytes and their structural placement.
For \textit{code}, this includes instruction-level patterns such as function prologues and memory accesses~\cite{xin2024firmporter,huang2024taie,xie2022rtosextracter}.
For \textit{data}, it includes address-like constants such as absolute pointers, jump tables, and vector-table entries, as well as hard-coded constants or structures~\cite{sivakumaran2021argxtract,wen2020firmxray}.
\highlight{Program Structure} captures relationships among recoverable program-analysis objects in the firmware, including feasible execution paths, inter-procedural reachability, caller-callee associations, and call-frequency or co-occurrence patterns that help analyze control- and data-flow~\cite{huang2024taie,cai2025coding,sivakumaran2021argxtract}.
\highlight{Semantics} anchor recovery in expected behavior, such as how a function uses its arguments, how state changes along an execution, or whether a code region exhibits behavior associated with a specific role~\cite{chen2022sfuzz,gritti2022heapster,gustafson2023shimware,sivakumaran2021argxtract}.
Finally, the \highlight{External References} category covers information that is not derivable from the firmware image alone, such as signature databases, corpora of known firmware, or analyst-provided configurations and policies~\cite{wen2020firmxray,xie2022rtosextracter,clements2020halucinator,van2024framed,friebertshauser2021polypyus,thomas2021cutting}.

\subsubsection{Recovery Origin}
\label{sec:approaches:recovery_classification:origin}
In our literature corpus we observe two types of metadata recovery approach origin.
First, in \highlight{Original} approaches, the authors contribute their own metadata recovery approach with new insights and different views on how to address the recovery problem.
Second, \highlight{Adapted} approaches build on methods proposed by prior work.
For instance, \texttt{FirmXRay}~\cite{wen2020firmxray} proposes an image base address recovery approach that has been widely adapted throughout research~\cite{brinza2026hestia,balgavy2024firmline,nino2024unveiling}.

\subsubsection{Dependency Sources}
\label{sec:approaches:recovery_classification:dependency}
\highlight{Emulation} uses firmware execution to infer metadata from observed behavior, such as discovering additional \ac{CFG} paths in \texttt{Jetset}~\cite{johnson2021jetset} or identifying memory-management functions through behavioral models in \texttt{HEAPSTER}~\cite{gritti2022heapster}.
A \highlight{Firmware Corpus} supports comparison with labeled firmware~\cite{xin2024firmporter,ruge2020frankenstein,hernandez2022firmwire} or matching through learned byte patterns~\cite{friebertshauser2021polypyus}.
\highlight{Specifications} provide information for identifying memory regions~\cite{sun2023feature,gustafson2023shimware,balgavy2024firmline,nino2024unveiling,turkistani2025recovering} or interpreting protocols~\cite{liu2024semantic,bley2025protocol,hernandez2017firmusb,kim2021basespec}.
\highlight{Target Hardware} requires physical access to obtain observations, such as execution traces, that support metadata inference~\cite{ruge2020frankenstein,gustafson2019toward,bashir2026boardrunner,jeong2025firmstate}.
Existing \highlight{Tools} support binary similarity matching through \texttt{Diaphora}~\cite{xie2022rtosextracter,koret2026diaphora} and architecture checking through function-discovery~\cite{balgavy2024firmline}.
\highlight{Trained Models} infer metadata from learned patterns, such as function boundaries from register manipulations in \texttt{Moye}~\cite{huang2025moye} or communication protocols associated with MMIO registers in \texttt{ProtoReveal}~\cite{turkistani2025recovering}.
\highlight{Vendor Resources} provide \acp{SDK} and libraries for functionality identification~\cite{zhu2019fiot,wen2020firmxray,zhao2022large,tsang2022fandemic,xie2022rtosextracter}, SVD files~\cite{bashir2026boardrunner,malaschonok2026identifying}, or configurations~\cite{sivakumaran2021argxtract,thomas2021cutting}.
Finally, \highlight{None Reported} indicates that a paper does not state a dependency for the corresponding recovery step.

\subsection{Recovery Anchor Landscape}
\label{sec:approaches:landscape}
\begin{table}[!tb]
    \centering
    \caption{Recovery approaches by anchor, origin, and dependency source, A paper can appear in both origin rows for the same metadata class.}
    \label{tab:approaches:characteristics}

    \small
    \setlength{\tabcolsep}{2pt}
    \renewcommand{\arraystretch}{1.2}
    \resizebox{\columnwidth}{!}{%
        \begin{tabular}{
            |
            c l |
            c c c c |
            c c |
            c c
            |
        }
            \hline

            & \textbf{Characteristic}
                & \taxref{isa}
                & \taxref{cds}
                & \taxref{fb}
                & \taxref{cfg}
                & \taxref{ba}
                & \taxref{mm}
                & \taxref{cc}
                & \taxref{dc} \\
            \hline

            \rowcolor{lightrow}
            & Image Structure & \cellhighlight{4} & \cellhighlight{3} & \cellhighlight{8} & \textcolor{gray}{--} & \cellhighlight{9} & 2 & 3 & 3 \\
            & Program Structure & 1 & 1 & 7 & \cellhighlight{9} & \textcolor{gray}{--} & 2 & 11 & 11 \\
            \rowcolor{lightrow}
            & Semantics & \textcolor{gray}{--} & 1 & \textcolor{gray}{--} & \textcolor{gray}{--} & \textcolor{gray}{--} & 3 & 12 & \cellhighlight{14} \\
            \multirow{-4}{*}{\rotatebox[origin=c]{90}{\scriptsize\textbf{\shortstack{Anchors}}}} & External References & 1 & \textcolor{gray}{--} & 1 & \textcolor{gray}{--} & \textcolor{gray}{--} & \cellhighlight{4} & \cellhighlight{13} & 7 \\
            \hline

            \rowcolor{lightrow}
            & Original & \cellhighlight{5} & \cellhighlight{5} & \cellhighlight{13} & \cellhighlight{8} & 3 & \cellhighlight{10} & \cellhighlight{33} & \cellhighlight{31} \\
            \multirow{-2}{*}{\rotatebox[origin=c]{90}{\scriptsize\textbf{\shortstack{Origin}}}} & Adapted & 1 & \textcolor{gray}{--} & 1 & 1 & \cellhighlight{6} & 1 & 3 & 1 \\
            \hline

            \rowcolor{lightrow}
            & Emulation & \textcolor{gray}{--} & \textcolor{gray}{--} & 1 & 2 & \textcolor{gray}{--} & \cellhighlight{4} & 10 & \cellhighlight{16} \\
            & Firmware Corpus & \textcolor{gray}{--} & \textcolor{gray}{--} & 1 & \textcolor{gray}{--} & \textcolor{gray}{--} & \textcolor{gray}{--} & 4 & 1 \\
            \rowcolor{lightrow}
            & Specifications & 1 & \textcolor{gray}{--} & \textcolor{gray}{--} & \textcolor{gray}{--} & \textcolor{gray}{--} & 1 & 3 & 7 \\
            & Target Hardware & \textcolor{gray}{--} & \textcolor{gray}{--} & 1 & 1 & \textcolor{gray}{--} & 2 & \textcolor{gray}{--} & 2 \\
            \rowcolor{lightrow}
            & Tool & 1 & \textcolor{gray}{--} & \textcolor{gray}{--} & \textcolor{gray}{--} & 2 & \textcolor{gray}{--} & 3 & \textcolor{gray}{--} \\
            & Trained Model & \textcolor{gray}{--} & 1 & 1 & \textcolor{gray}{--} & \textcolor{gray}{--} & 1 & 1 & \textcolor{gray}{--} \\
            \rowcolor{lightrow}
            & Vendor Resource & \cellhighlight{3} & \textcolor{gray}{--} & \textcolor{gray}{--} & \textcolor{gray}{--} & 1 & 2 & 10 & 6 \\
            \multirow{-8}{*}{\rotatebox[origin=c]{90}{\scriptsize\textbf{\shortstack{Dependency\\Source}}}} & None Reported & 2 & \cellhighlight{4} & \cellhighlight{11} & \cellhighlight{6} & \cellhighlight{6} & 2 & \cellhighlight{12} & 4 \\
            \hline
        \end{tabular}%
    }
\end{table}

Across the literature corpus, recovery evidence varies with what an analysis seeks to determine about the firmware.
\autoref{tab:approaches:characteristics} counts distinct papers by recovery characteristic and metadata class.
All nine papers recovering the image base address use image structure to relate firmware offsets to possible memory pointers.
A wider range of evidence appears when papers interpret code and data at those locations.
Both context classes use all four recovery anchors, with external references most frequent for code context and semantics for data context.

Following two analyses from firmware loading to their downstream objectives helps explain this contrast.
Both \texttt{FirmXRay}~\cite{wen2020firmxray} and \texttt{HEAPSTER}~\cite{gritti2022heapster} need to establish where an image is loaded, and \texttt{HEAPSTER} accepts the base address as input or obtains it during setup using \texttt{FirmXRay}'s method.
However, once the firmware image is properly loaded, their research objectives diverge.
\texttt{FirmXRay} uses call identifiers defined in vendor \acp{SDK} to recognize Bluetooth configuration calls and locate the configuration data passed to them.
\texttt{HEAPSTER} needs to identify allocators, so it executes candidate functions and observes whether they return distinct addresses in the heap. Both recover code context.
The particular role each seeks explains why an \ac{SDK} identifier is informative in one analysis and allocation behavior in the other.

These examples reveal two distinct challenges for comparing metadata recovery approaches.
First, approaches addressing the same metadata class may seek to recover different properties, as illustrated by \texttt{FirmXRay}~\cite{wen2020firmxray} and \texttt{HEAPSTER}~\cite{gritti2022heapster} for code context.
Comparing their correctness therefore requires establishing which specific functionality each approach seeks to identify.
Second, even when approaches seek the same metadata, they rely on different evidence to distinguish possible candidates.
For instance, image base address recovery approaches use references to functions or strings to distinguish candidate pointers, potentially resolving different ambiguities.
Consequently, evaluating recovery approaches requires not only checking whether the intended metadata was recovered, but also examining whether the evaluated firmware varies the properties on which the inference depends.
We examine how existing validation practices support such assessments in~\S\ref{sec:validation} and revisit the image base address example in~\S\ref{sec:discussion:principled_recovery}.

\insight[ins:approaches]{%
    Within context analysis, methods may recover different properties of code or data because they serve different analysis goals.
    Even when methods seek the same result, they may use different evidence to identify the correct metadata.
    One method may therefore distinguish between candidates that another cannot.
}
\section{Validating Metadata Recovery Approaches}
\label{sec:validation}
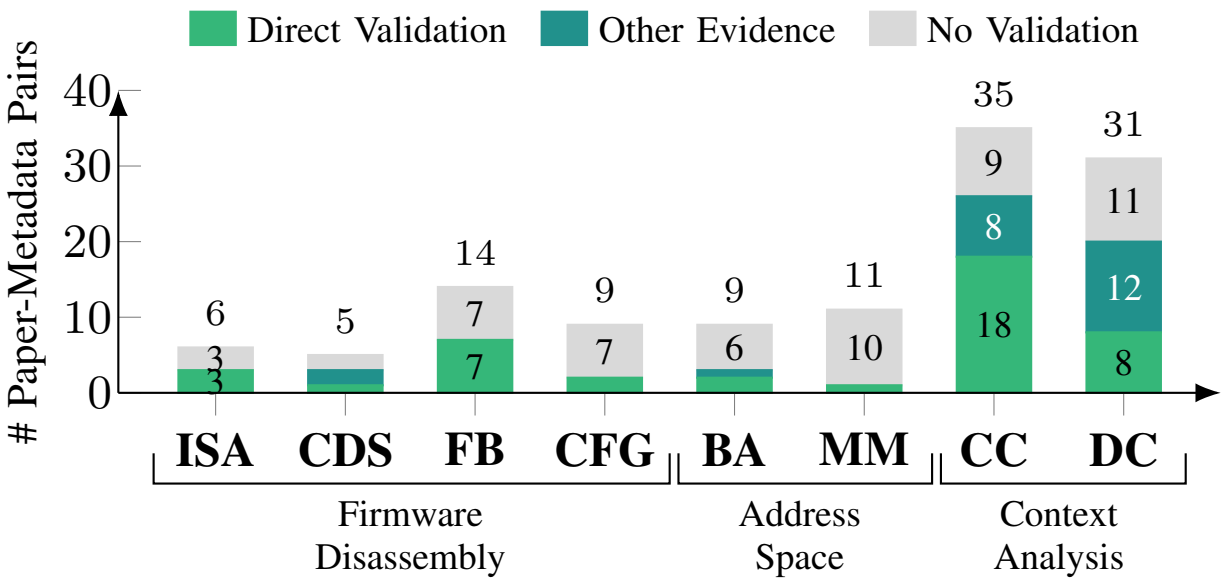
\begin{figure}[!tp]
    \centering
    \small
    \begin{tikzpicture}
        \begin{axis}[
            scale only axis,
            width=\dimexpr\columnwidth-28pt\relax,
            height=2cm,
            ybar,
            bar width=14pt,
            ymin=0,
            ymax=40,
            xmin=0.25, xmax=8.75,
            xtick=\empty,
            ytick=\empty,
            axis lines=none
        ]
            \addplot+[
                fill=color_bar_none,
                draw=none,
                nodes near coords,
                nodes near coords style={anchor=south,yshift=1pt,font=\scriptsize,color=black},
            ] table[col sep=comma,x=X,y=Total] {data/metadata_approach_validation.csv};
        \end{axis}

        \begin{axis}[
            scale only axis,
            width=\dimexpr\columnwidth-28pt\relax,
            height=2cm,
            ybar stacked,
            bar width=14pt,
            ymin=0,
            ymax=40,
            ytick distance=10,
            ylabel near ticks,
            ylabel={\footnotesize\# Paper-Metadata Pairs},
            ylabel style={inner sep=0pt},
            ylabel shift=2pt,
            yticklabel style={inner sep=1pt},
            xmin=0.25, xmax=8.75,
            xtick={1,2,3,4,5,6,7,8},
            xticklabels={
                {\taxref{isa}}, {\taxref{cds}},
                {\taxref{fb}}, {\taxref{cfg}},
                {\taxref{ba}}, {\taxref{mm}},
                {\taxref{cc}}, {\taxref{dc}}
            },
            xticklabel style={anchor=north},
            xtick align=outside,
            axis lines*=left,
            axis line style={-Latex},
            axis on top=true,
            clip=false,
            legend columns=3,
            legend image code/.code={
                \draw[#1] (0cm,-0.08cm) rectangle (0.30cm,0.14cm);
            },
            legend style={
                at={(0.5,1.08)},
                anchor=south,
                draw=none,
                font=\scriptsize,
                inner xsep=2pt,
                inner ysep=1pt,
                cells={anchor=west},
                /tikz/every even column/.append style={column sep=0.15cm},
            },
            nodes near coords,
            every node near coord/.append style={
                text=black,
                font=\scriptsize,
                /pgf/number format/fixed
            }
        ]
            \addplot+[
                fill=color_bar2,
                draw=color_bar2,
                forget plot,
                visualization depends on={value \thisrow{DirectCheck} \as \rawvalue},
                nodes near coords={\ifnum\rawvalue>2 \rawvalue\fi},
                nodes near coords style={anchor=center},
            ] table[col sep=comma,x=X,y=DirectCheck] {data/metadata_approach_validation.csv};

            \addplot+[
                fill=color_bar3,
                draw=color_bar3,
                forget plot,
                visualization depends on={value \thisrow{NonDirectOnly} \as \rawvalue},
                nodes near coords={\ifnum\rawvalue>2 \rawvalue\fi},
                nodes near coords style={anchor=center, text=white},
            ] table[col sep=comma,x=X,y=NonDirectOnly] {data/metadata_approach_validation.csv};

            \addplot+[
                fill=color_bar_none,
                draw=color_bar_none,
                forget plot,
                visualization depends on={value \thisrow{NotValidated} \as \rawvalue},
                nodes near coords={\ifnum\rawvalue>2 \rawvalue\fi},
                nodes near coords style={anchor=center},
            ] table[col sep=comma,x=X,y=NotValidated] {data/metadata_approach_validation.csv};

            \addlegendimage{fill=color_bar2,draw=color_bar2}
            \addlegendentry{Direct Validation}
            \addlegendimage{fill=color_bar3,draw=color_bar3}
            \addlegendentry{Other Evidence}
            \addlegendimage{fill=color_bar_none,draw=color_bar_none}
            \addlegendentry{No Validation}

            \draw[line width=.4pt]
                (rel axis cs:0.032,-0.20) -- (rel axis cs:0.032,-0.30)
                -- (rel axis cs:0.500,-0.30) -- (rel axis cs:0.500,-0.20);
            \node[anchor=north,font=\scriptsize,align=center]
                at (rel axis cs:0.265,-0.30) {Firmware\\Disassembly};

            \draw[line width=.4pt]
                (rel axis cs:0.508,-0.20) -- (rel axis cs:0.508,-0.30)
                -- (rel axis cs:0.738,-0.30) -- (rel axis cs:0.738,-0.20);
            \node[anchor=north,font=\scriptsize,align=center]
                at (rel axis cs:0.618,-0.30) {Address\\Space};

            \draw[line width=.4pt]
                (rel axis cs:0.746,-0.20) -- (rel axis cs:0.746,-0.30)
                -- (rel axis cs:0.968,-0.30) -- (rel axis cs:0.968,-0.20);
            \node[anchor=north,font=\scriptsize,align=center]
                at (rel axis cs:0.853,-0.30) {Context\\Analysis};
        \end{axis}
    \end{tikzpicture}
    \caption{Validation evidence for metadata recovery by metadata class.}
    \label{fig:validation:approach_validation}
\end{figure}

The recovery anchors examined in the previous section describe the evidence used to infer missing metadata, but do not establish whether these inferences are correct.
For example, an analysis may successfully process the functions identified by a reverse-engineering tool while leaving functions missed by that tool unexamined.
Consequently, downstream success alone does not establish the correctness of individual metadata recovery steps.
We therefore examine whether and how the literature validates recovered metadata independently of downstream analysis.
For this assessment, we count each paper once for every metadata class for which it describes a recovery approach.
\autoref{fig:validation:approach_validation} shows that of the $120$ paper-metadata pairs, $65$ ($54.2\%$) reported evidence linked to recovery.
We counted $42$ pairs ($35\%$) as directly validated because the study checked at least one recovered output against a reference value or an explicit correctness criterion.
Here, tool agreement alone counted as other evidence.
For image base address recovery, only two of nine cases receive direct validation, while one reports tool agreement.
We also observe that direct validation is more common in metadata-centric research than in papers that embed recovery within a broader analysis (\S\ref{sec:challenges}).

\subsection{Validation Taxonomy}
\label{sec:validation:taxonomy}
To examine what the reported validation establishes, we distinguish three characteristics of the evaluation.
\textit{Recovery Evidence} describes how the recovered metadata is checked, \textit{Reference Availability} determines which errors can be identified, and \textit{Firmware Provenance} characterizes the firmware on which recovery is evaluated.
Together, these characteristics allow us to assess what the reported validation demonstrates about the correctness of metadata recovery and how far these findings extend beyond the evaluated firmware.

\subsubsection{Recovery Evidence}
We classify how evaluations check recovered metadata as \textit{recovery evidence}.
A \highlight{reference comparison} compares recovered metadata against expected values from debug builds, source code, linker maps, vendor specifications, device observations, or manual reconstruction.
For example, \texttt{FirmXRay}~\cite{wen2020firmxray} compares recovered base addresses against known addresses for $42$ identifiable firmware update images.
A \highlight{targeted check} examines a specific prediction, property, or failure against an identifiable criterion, as when \texttt{FirmWire}~\cite{hernandez2022firmwire} traces a failed analysis to an incorrectly resolved allocator.
Finally, \highlight{tool agreement} compares recovered metadata across different tools on the same firmware, establishing agreement or disagreement without independently confirming correctness.
For instance, \texttt{FirmLine}~\cite{balgavy2024firmline} compares its base address recovery results with \texttt{FirmXRay}.

\subsubsection{Reference Availability}
Reference availability describes which expected results the authors can establish for the output within the evaluated scope and whether a reference was available.
We distinguish four cases.
\highlight{Available} means that the expected values or labels are established for the recovered output on a defined set of targets.
\highlight{Partial} means that the paper establishes expected behavior or labels for selected cases, detections, or properties within the evaluated scope. 
\highlight{Reported} means that the paper states that it used a reference but leaves the extent of the underlying labels unclear.
\highlight{Not reported} means that no independent expected value was given for the recovered metadata, although a different tool can still provide estimates for comparison.

\subsubsection{Firmware Provenance}
The \textit{firmware provenance} describes the origin of the evaluated firmware image.
The \highlight{research} category covers experimental builds, unit tests, benchmark firmware, and developer examples.
This includes existing demos collected from \acp{SDK} or repositories.
A \highlight{product} firmware image comes from a release for an actual product or from a deployed device.
We use \highlight{mixed} when both research and product firmware were used and \highlight{unspecified} when the origin of the firmware remains unresolved.

\subsection{Validation Practices}
\label{sec:validation:practices}
\begin{table}[!tp]
    \centering
    \caption{
        Validation practices by metadata class, reference availability, and firmware provenance.
    }
    \label{tab:validation}

    \begingroup
        \scriptsize
        \setlength{\tabcolsep}{1pt}
        \renewcommand{\arraystretch}{1.15}

        \newcommand{\validationReference}{\shortstack[l]{Reference\\comparison}}
        \newcommand{\validationTargeted}{\shortstack[l]{Targeted\\check}}
        \newcommand{\validationAgreement}{\shortstack[l]{Tool\\agreement}}
        \newcommand{\validationReported}{Reported$^{*}$}
        \newcommand{\validationResearch}{Research}
        \newcommand{\validationProduct}{Product}

        \setbox0=\hbox{%
            \begin{tabular}{
                | l | l | l |
                c c c c |
                c c |
                c c |
            }
                \hline
                \cline{1-11}
                \textbf{Evidence} &
                    \textbf{Reference} &
                    \textbf{Provenance} &
                    \taxref{isa} & \taxref{cds} & \taxref{fb} & \taxref{cfg} &
                    \taxref{ba} & \taxref{mm} & \taxref{cc} & \taxref{dc} \\
                \hline

                \rowcolor{lightrow}[\dimexpr\tabcolsep-\arrayrulewidth\relax][\dimexpr\tabcolsep-\arrayrulewidth\relax]
                &  & \validationResearch & \cellhighlight{1} & \textcolor{gray}{--} & \cellhighlight{2} & \cellhighlight{2} & \cellhighlight{1} & \cellhighlight{1} & \cellhighlight{6} & \cellhighlight{6} \\
                \cline{3-11}
                \noalign{\vskip\arrayrulewidth}
                &  & \validationProduct & \cellhighlight{1} & \textcolor{gray}{--} & \cellhighlight{2} & \textcolor{gray}{--} & \cellhighlight{1} & \textcolor{gray}{--} & 2 & 1 \\
                \cline{3-11}
                \noalign{\vskip\arrayrulewidth}
                \rowcolor{lightrow}[\dimexpr\tabcolsep-\arrayrulewidth\relax][\dimexpr\tabcolsep-\arrayrulewidth\relax]
                &  & Mixed & \cellhighlight{1} & \textcolor{gray}{--} & \cellhighlight{2} & \textcolor{gray}{--} & \textcolor{gray}{--} & \textcolor{gray}{--} & 1 & \textcolor{gray}{--} \\
                \cline{3-11}
                \noalign{\vskip\arrayrulewidth}
                & \multirow{-4}{*}{Available} & Unspecified & \textcolor{gray}{--} & \textcolor{gray}{--} & \textcolor{gray}{--} & \textcolor{gray}{--} & \textcolor{gray}{--} & \textcolor{gray}{--} & 2 & \textcolor{gray}{--} \\
                \cline{2-11}
                \noalign{\vskip\arrayrulewidth}
                \rowcolor{lightrow}[\dimexpr\tabcolsep-\arrayrulewidth\relax][\dimexpr\tabcolsep-\arrayrulewidth\relax]
                &  & \validationResearch & \textcolor{gray}{--} & \textcolor{gray}{--} & \textcolor{gray}{--} & \textcolor{gray}{--} & \textcolor{gray}{--} & \textcolor{gray}{--} & 1 & 1 \\
                \cline{3-11}
                \noalign{\vskip\arrayrulewidth}
                & \multirow{-2}{*}{Partial} & \validationProduct & \textcolor{gray}{--} & \textcolor{gray}{--} & \textcolor{gray}{--} & \textcolor{gray}{--} & \textcolor{gray}{--} & \textcolor{gray}{--} & \textcolor{gray}{--} & 1 \\
                \cline{2-11}
                \noalign{\vskip\arrayrulewidth}
                \rowcolor{lightrow}[\dimexpr\tabcolsep-\arrayrulewidth\relax][\dimexpr\tabcolsep-\arrayrulewidth\relax]
                &  & \validationProduct & \textcolor{gray}{--} & \textcolor{gray}{--} & 1 & \textcolor{gray}{--} & \textcolor{gray}{--} & \textcolor{gray}{--} & \textcolor{gray}{--} & \textcolor{gray}{--} \\
                \cline{3-11}
                \noalign{\vskip\arrayrulewidth}
                \multirow{-8}{*}{\validationReference} & \multirow{-2}{*}{\validationReported} & Unspecified & \textcolor{gray}{--} & \cellhighlight{1} & \textcolor{gray}{--} & \textcolor{gray}{--} & \textcolor{gray}{--} & \textcolor{gray}{--} & \textcolor{gray}{--} & \textcolor{gray}{--} \\
                \hline
                \rowcolor{lightrow}[\dimexpr\tabcolsep-\arrayrulewidth\relax][\dimexpr\tabcolsep-\arrayrulewidth\relax]
                &  & \validationProduct & \cellhighlight{1} & \textcolor{gray}{--} & \textcolor{gray}{--} & \textcolor{gray}{--} & \textcolor{gray}{--} & \textcolor{gray}{--} & \cellhighlight{6} & \textcolor{gray}{--} \\
                \cline{3-11}
                \noalign{\vskip\arrayrulewidth}
                &  & \validationResearch & \textcolor{gray}{--} & \textcolor{gray}{--} & 1 & \textcolor{gray}{--} & \textcolor{gray}{--} & \textcolor{gray}{--} & 2 & 1 \\
                \cline{3-11}
                \noalign{\vskip\arrayrulewidth}
                \rowcolor{lightrow}[\dimexpr\tabcolsep-\arrayrulewidth\relax][\dimexpr\tabcolsep-\arrayrulewidth\relax]
                &  & Unspecified & \textcolor{gray}{--} & \textcolor{gray}{--} & \textcolor{gray}{--} & \textcolor{gray}{--} & \textcolor{gray}{--} & \textcolor{gray}{--} & 2 & \textcolor{gray}{--} \\
                \cline{3-11}
                \noalign{\vskip\arrayrulewidth}
                \multirow{-4}{*}{\validationTargeted} & \multirow{-4}{*}{Partial} & Mixed & \textcolor{gray}{--} & \textcolor{gray}{--} & \textcolor{gray}{--} & \textcolor{gray}{--} & \textcolor{gray}{--} & \textcolor{gray}{--} & 1 & \textcolor{gray}{--} \\
                \hline
                \rowcolor{lightrow}[\dimexpr\tabcolsep-\arrayrulewidth\relax][\dimexpr\tabcolsep-\arrayrulewidth\relax]
                &  & Mixed & \textcolor{gray}{--} & \textcolor{gray}{--} & \cellhighlight{2} & \textcolor{gray}{--} & \textcolor{gray}{--} & \textcolor{gray}{--} & \textcolor{gray}{--} & \textcolor{gray}{--} \\
                \cline{3-11}
                \noalign{\vskip\arrayrulewidth}
                & \multirow{-2}{*}{Available} & \validationProduct & \textcolor{gray}{--} & \textcolor{gray}{--} & 1 & \textcolor{gray}{--} & \textcolor{gray}{--} & \textcolor{gray}{--} & \textcolor{gray}{--} & \textcolor{gray}{--} \\
                \cline{2-11}
                \noalign{\vskip\arrayrulewidth}
                \rowcolor{lightrow}[\dimexpr\tabcolsep-\arrayrulewidth\relax][\dimexpr\tabcolsep-\arrayrulewidth\relax]
                & Not reported & \validationProduct & \textcolor{gray}{--} & \textcolor{gray}{--} & \textcolor{gray}{--} & \textcolor{gray}{--} & \cellhighlight{1} & \textcolor{gray}{--} & \textcolor{gray}{--} & \textcolor{gray}{--} \\
                \cline{2-11}
                \noalign{\vskip\arrayrulewidth}
                \multirow{-4}{*}{\validationAgreement} & Partial & \validationResearch & \textcolor{gray}{--} & \textcolor{gray}{--} & \textcolor{gray}{--} & 1 & \textcolor{gray}{--} & \textcolor{gray}{--} & \textcolor{gray}{--} & \textcolor{gray}{--} \\

                \hline
                \multicolumn{11}{l}{\scriptsize $^{*}$ Coverage unspecified. Dashes: zero; blue: column maxima.} \\
            \end{tabular}%
        }

        \leavevmode
        \ifdim\wd0>\columnwidth
            \resizebox{\columnwidth}{!}{\box0}
        \else
            \box0
        \fi
        \par
    \endgroup
\end{table}

We apply the introduced taxonomy to the subset of our literature corpus that explicitly assesses the output of a proposed metadata recovery approach.
\autoref{tab:validation} summarizes the resulting combinations of recovery evidence, reference availability, and firmware provenance across the metadata classes.
Each combination of validation practice, reference availability, and firmware provenance counts distinct papers per metadata class.
A paper can therefore appear in several rows when it uses complementary checks.
We examine what these checks establish about the recovered outputs and how far that evidence extends beyond the evaluated firmware image.
Additionally, \autoref{tab:appendix:dataset_numbers} (Appendix~\ref{sec:appendix:firmware_datasets:distribution}) summarizes the reported firmware counts by provenance and, where applicable, acquisition method.

\subsubsection{Correctness}
The largest group in~\autoref{tab:validation} consists of $19$ assignments comparing recovered outputs against available references on research firmware.
When a reference enumerates the expected metadata, it can expose both incorrect predictions and omissions.
A targeted check can answer a narrower question in this case.
Nino et al.~\cite{nino2024unveiling}, for example, manually inspected the Bluetooth library matches that \texttt{SimMatch} reported in Xtensa firmware.
They found two false positives among their $144$ matches, while the number of libraries missed by the matcher remains open.
Furthermore, tool agreement complements these practices by showing where methods produce different answers on the same firmware image.
The authors of \texttt{TaiE}~\cite{huang2024taie} used symbol-derived function locations to measure precision and recall, then inspected disagreement with other tools.
On one product image, \texttt{IDA Pro} identified a function that \texttt{TaiE} missed because the function called \texttt{exit} without restoring the stack.
The reference made the omission measurable in this case, the tool comparison flagged it for inspection, and inspection explained why it occurred.
A function missed by both tools would therefore remain invisible in their agreement alone.

\subsubsection{Generalizability}
Applying a recovery approach to additional firmware image does not necessarily extend its correctness assessment on those images.
\autoref{tab:validation} shows seven assignments comparing recovered metadata against available references on product firmware and four on mixed firmware corpora.
For example, \texttt{argXtract}~\cite{sivakumaran2021argxtract} checked recovered configurations against known settings in ten generated binaries and against observations of a retail activity tracker, while its larger case study applied the method to $243$ Nordic binaries.
The device check establishes correctness for the tracker's configuration, whereas the larger study demonstrates the range of images analyzed.
Whether such results transfer to new firmware also depends on the recovery evidence identified in~\S\ref{sec:approaches}.
For \texttt{Polypyus}~\cite{friebertshauser2021polypyus}, stack canaries introduced in a smartphone firmware image changed function prologues and impaired matchers built from firmware without canaries.
Consequently, assessing transfer requires considering not only where a recovery approach was applied, but also which results were checked and whether the evidence supporting recovery remains applicable.

\insight[ins:validation]{%
    Recovery approaches may be applied to more firmware images than those checked for correctness.
    Tool disagreements can help identify and explain individual errors, but cannot reveal metadata missed by all tools.
    An independent reference can expose these shared omissions, which comparisons between tools alone cannot detect.
}
\section{Discussion}
\label{sec:discussion}
Differences in what studies assume, recover, and validate make approaches difficult to compare and limit claims about transfer to unseen firmware.
To examine the practical consequences, we investigate whether fixed recovery logic produces different results across reverse-engineering backends (\S\ref{sec:discussion:current:assumptions}),  and whether apparent success in image base address recovery can arise from offset assumptions shared by recovery cues and evaluation references (\S\ref{sec:discussion:principled_recovery}).
We discuss these findings in the broader context of metadata recovery research (\S\ref{sec:discussion:current}), identify open challenges (\S\ref{sec:discussion:open_challenges}), and offer recommendations (\S\ref{sec:discussion:recommendations}).

\subsection{Metadata Recovery in Current Research}
\label{sec:discussion:current}

\subsubsection{Scope and Limits of Prior Knowledge}
\label{sec:discussion:current:scope}
A reference manual can constrain a metadata recovery problem without necessarily resolving it.
For example, the \texttt{STM32F407} reference manual~\cite{st2026stm32f407} specifies the flash range of a device, but this range may contain both a bootloader and an application at different addresses.
Even with the correct manual, the exact image base address of the application remains undetermined.
An analysis that takes this address as given therefore starts with more knowledge than the manual alone establishes.

The extent to which prior knowledge helps recover metadata depends on how precisely the target is known.
Knowing the CPU core, such as the \texttt{Cortex\-M4}\cite{arm2020cortexm4}, establishes the instruction set architecture and a coarse memory map with architectural regions for code and RAM.
Knowing the MCU model further allows analysts to identify individual peripheral registers from its reference manual, providing part of the data context needed to interpret MMIO accesses.
Knowledge of the device can point to candidate drivers in relevant \acp{HAL} and \acp{BSP}, although establishing which routines the firmware uses still requires evidence from the image or its build.
Finally, for a matching firmware build, a linker map can establish where the application was linked within flash, while symbols can help identify function boundaries and assign code context.

These distinctions matter because many studies, particularly in dynamic analysis, rely on prior target knowledge to supply metadata prerequisites.
The usefulness of such resources depends not only on their availability and accessibility, but also on their applicability to the target firmware and their sufficiency to establish the required metadata.
Consequently, a prerequisite may be reproducible under the evaluated conditions without being directly obtainable for another firmware image.

\insight[ins:discussion:current]{%
    Access to external information does not mean that the required metadata is available.
    Depending on how well this information matches the firmware, it may provide the metadata, narrow down possible values, or leave the problem unresolved.
    Thus, assuming access to external resources is different from assuming that the metadata is already known.
}

\subsubsection{Analysis Assumptions and Research Dependencies}
\label{sec:discussion:current:assumptions}
Reusing a framework carries forward its analysis capabilities and can also carry forward its assumptions about metadata.
\texttt{FirmUSB}~\cite{hernandez2017firmusb} makes these dependencies explicit.
Its \texttt{Fie}~\cite{davidson2013fie} implementation requires a supplied memory layout and interrupt-handler boundaries.
Further, its \texttt{angr}~\cite{shoshitaishvili2016sok} implementation discovers interrupt handlers in its loader, locates USB descriptor candidates by signature scanning.
\texttt{Hoedur}~\cite{scharnowski2023hoedur} reports $12\%$ higher coverage on average than \texttt{Fuzzware}~\cite{scharnowski2022fuzzware} on the \texttt{Fuzzware} CVE targets, using converted configurations that supply the memory mappings.
These examples show how progress in downstream analysis can co-exist with persistent metadata prerequisites.

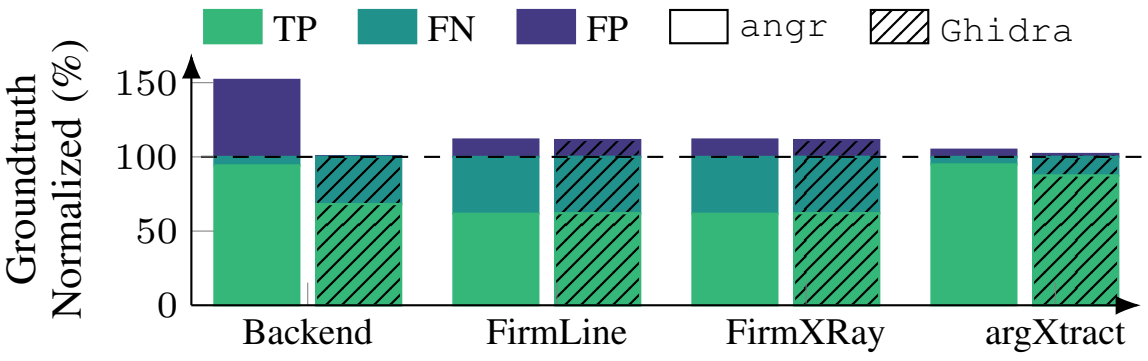
\begin{figure}[!tp]
    \centering
    \scriptsize
    \begin{tikzpicture}
        \pgfplotstableread[col sep=comma]{data/evaluation_function_boundaries_odd.csv}\fbdataodd
        \pgfplotstableread[col sep=comma]{data/evaluation_function_boundaries_even.csv}\fbdataeven
        \begin{axis}[
            axis on top,
            width=.95\columnwidth,
            height=3.25cm,
            ybar stacked,
            bar width=16pt,
            ymin=0,
            ymax=170,
            ylabel={\footnotesize \shortstack{Groundtruth\\Normalized (\%)}},
            xtick={1.5,3.95,6.4,8.85},
            xticklabels={
                Backend,
                FirmLine,
                FirmXRay,
                argXtract
            },
            axis lines*=left,
            axis line style={-Latex},
            enlarge x limits=0.08,
            legend columns=5,
            legend style={
                at={(0,1.2)},
                anchor=north west,
                draw=none,
                inner xsep=2pt,
                inner ysep=1pt,
                cells={anchor=center},
                nodes={inner ysep=1pt},
                /tikz/every even column/.append style={column sep=0.2cm},
            },
            clip=false
        ]
            \draw[dashed, black] (axis cs:0.45,100) -- (axis cs:9.75,100);

            \addplot+[
                fill=color_bar2,
                draw=color_bar2,
                forget plot
            ] table[
                col sep=comma,
                y=TP_Percentage,
                x expr=\thisrow{X} + 0.35*floor((\thisrow{X}-1)/2)
            ] {\fbdataodd};

            \addplot+[
                fill=color_bar3,
                draw=color_bar3,
                forget plot
            ] table[
                col sep=comma,
                y=FN_Percentage,
                x expr=\thisrow{X} + 0.35*floor((\thisrow{X}-1)/2)
            ] {\fbdataodd};

            \addplot+[
                fill=color_bar4,
                draw=color_bar4,
                forget plot
            ] table[
                col sep=comma,
                y=FP_Percentage,
                x expr=\thisrow{X} + 0.35*floor((\thisrow{X}-1)/2)
            ] {\fbdataodd};

            \addplot+[
                fill=color_bar2,
                draw=color_bar2,
                postaction={pattern=north east lines, pattern color=black},
                forget plot,
            ] table[
                col sep=comma,
                y=TP_Percentage,
                x expr=\thisrow{X} + 0.35*floor((\thisrow{X}-1)/2)
            ] {\fbdataeven};

            \addplot+[
                fill=color_bar3,
                draw=color_bar3,
                postaction={pattern=north east lines, pattern color=black},
                forget plot
            ] table[
                col sep=comma,
                y=FN_Percentage,
                x expr=\thisrow{X} + 0.35*floor((\thisrow{X}-1)/2)
            ] {\fbdataeven};

            \addplot+[
                fill=color_bar4,
                draw=color_bar4,
                postaction={pattern=north east lines, pattern color=black},
                forget plot
            ] table[
                col sep=comma,
                y=FP_Percentage,
                x expr=\thisrow{X} + 0.35*floor((\thisrow{X}-1)/2)
            ] {\fbdataeven};

            \addlegendimage{
                legend image code/.code={
                    \draw[fill=color_bar2,draw=color_bar2] (0cm,-0.08cm) rectangle (0.38cm,0.14cm);
                }
            }
            \addlegendentry{TP}

            \addlegendimage{
                legend image code/.code={
                    \draw[fill=color_bar3,draw=color_bar3] (0cm,-0.08cm) rectangle (0.38cm,0.14cm);
                }
            }
            \addlegendentry{FN}

            \addlegendimage{
                legend image code/.code={
                    \draw[fill=color_bar4,draw=color_bar4] (0cm,-0.08cm) rectangle (0.38cm,0.14cm);
                }
            }
            \addlegendentry{FP}

            \addlegendimage{
                legend image code/.code={
                    \draw[draw=black] (0cm,-0.08cm) rectangle (0.38cm,0.14cm);
                }
            }
            \addlegendentry{\texttt{angr}}

            \addlegendimage{
                legend image code/.code={
                    \draw[pattern=north east lines, pattern color=black,draw=black] (0cm,-0.08cm) rectangle (0.38cm,0.14cm);
                }
            }
            \addlegendentry{\texttt{Ghidra}}
        \end{axis}
    \end{tikzpicture}
    \caption{Function boundary identification outcomes across reverse engineering backends and representative recovery approaches. \textit{TP}, \textit{FN}, and \textit{FP} are normalized by the number of ground-truth functions.}
    \label{fig:discussion:function_boundaries}
\end{figure}

To isolate what each recovery approach contributes beyond its backend, we reimplemented function-entry identification techniques from \texttt{FirmLine}~\cite{balgavy2024firmline}, \texttt{FirmXRay}~\cite{wen2020firmxray}, and \texttt{argXtract}~\cite{sivakumaran2021argxtract} using a common interface for \texttt{angr} and \texttt{Ghidra}.
We compared function entries before and after recovery against ELF-derived references for $52$ of $55$ stripped images from the UCSB Monolithic Firmware Dataset~\cite{ucsb2025monolithic}, after normalizing Thumb addresses.
For functions linked to run in RAM, we mapped their ELF addresses to raw-image offsets and verified the mapping against the raw bytes.
Both \texttt{argXtract} runs used the ELF-derived image base address.
We excluded three \texttt{Contiki-NG} images whose reference offsets originate from an ELF segment preceding the raw image (\S\ref{sec:discussion}).
\autoref{fig:discussion:function_boundaries} shows \ac{TP}, \ac{FN}, and \ac{FP}.
True positives are reference entries the analysis identified, false negatives are reference entries it missed, and false positives are identified entries absent from the ELF-derived reference.
Across all three reimplementations, false positives decreased with \texttt{angr} but increased with \texttt{Ghidra}.
Moreover, \texttt{argXtract} recovered additional reference entries while also removing previously identified entries.
\texttt{FirmLine} and \texttt{FirmXRay} produced identical entry sets within each backend and exhibited the same reversal.
These changes in recovery performance must be addressed relative to each baseline of the corresponding backend.

\insight[ins:discussion:dependencies]{%
    Progress in firmware analysis can coexist with persistent metadata prerequisites.
    A downstream gain can leave the analyst responsible for supplying the same metadata, while a recovery step's contribution depends on what its backend already recovers.
    When successive papers leave these starting conditions implicit, it becomes difficult to establish how much of the recovery problem each has solved.
}

\subsubsection{Principled Understanding of Metadata Recovery}
\label{sec:discussion:principled_recovery}
A heuristic can select an image base address even when its evidence supports multiple candidates.
For a linearly mapped image, a valid absolute pointer $p$ to an image-relative offset $o$ constrains the base address to $b=p-o$~\cite{wen2020firmxray,balgavy2024firmline}.
However, if $p$ could refer to either $o_1$ or $o_2$, both $p-o_1$ and $p-o_2$ remain plausible.
Existing approaches distinguish such candidates through different evidence: function entries, strings, and vector tables in \texttt{FirmXRay}~\cite{wen2020firmxray}, recognized function entries in \texttt{FirmLine}~\cite{balgavy2024firmline}, string references in \texttt{SFuzz}~\cite{chen2022sfuzz}, and vector-table and default-handler patterns in \texttt{argXtract}~\cite{sivakumaran2021argxtract}.
Yet, as Li et al.~\cite{li2026sok} observe, these heuristics can leave multiple plausible candidates.
While reference comparisons can confirm agreement with a recorded base (\S\ref{sec:validation}), its uniqueness depends on whether the evidence rules out other candidates.

\begin{figure}[!tp]
    \centering
    \scriptsize
    \begin{tikzpicture}
        \pgfplotstableread[col sep=comma]{data/evaluation_image_base_address.csv}\datatable

        \begin{axis}[
            axis on top,
            width=.98\columnwidth,
            height=3.25cm,
            ybar stacked,
            bar width=16pt,
            ymin=0,
            ymax=60,
            ytick={0, 25, 55},
            ylabel={\#Samples},
            xtick=data,
            xticklabels from table={\datatable}{label},
            xticklabel style={
                rotate=45,
                anchor=east
            },
            axis lines*=left,
            axis line style={-Latex},
            legend columns=4,
            legend style={
                at={(0.5,.95)},
                anchor=south,
                draw=none,
                fill=none,
                cells={anchor=center},
                /tikz/every even column/.append style={column sep=0.25cm}
            },
            legend image code/.code={
                \draw[#1, draw=white] (0cm,-0.08cm) rectangle (0.38cm,0.14cm);
            },
            clip=false
        ]

            \addplot+[
                fill=color_bar2,
                draw=color_bar2
            ] table[x=x,y=TP] {\datatable};

            \addplot+[
                fill=color_bar4,
                draw=color_bar4
            ] table[x=x,y=FP] {\datatable};

            \addplot+[
                fill=orange!65,
                draw=orange!65]
                table[x=x,y=Tied] {\datatable};

            \addplot+[
                fill=color_bar_none,
                draw=color_bar_none
            ] table[x=x,y=Failed] {\datatable};

            \legend{TP, FP, Tied, No Recovery}
        \end{axis}
    \end{tikzpicture}
    \caption{Image base address recovery results across different heuristics. \textbf{Def. IH}: Default Interrupt Handler, \textbf{Calls}: Function Calls, \textbf{Str.}: Strings, \textbf{VT}: Vector Table.}
    \label{fig:discussion:base_address}
\end{figure}
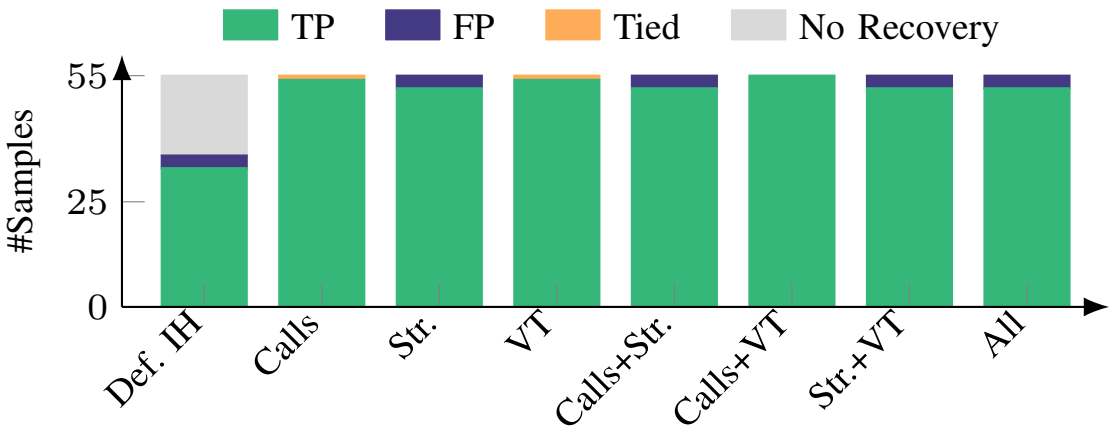

We evaluated image base address recovery on $55$ stripped images from the UCSB Monolithic Firmware Dataset~\cite{ucsb2025monolithic}.
For each candidate base, we counted correspondences from calls, decodable strings, and vector-table entries, combining their scores and evaluating the default-handler pattern separately.
The call and vector-table heuristics used function-entry offsets measured from the recorded ELF segment base.
As shown in~\autoref{fig:discussion:base_address}, the call and vector-table heuristics each yielded $54$ \ac{TP}, one tie for first place, and $0$ \ac{FP} against the recorded ELF base. Combining them yielded $55$ true positives.
However, this establishes agreement with the recorded reference rather than independently confirming the placement of the raw firmware image.
In three \texttt{Contiki-NG} images, string-based evidence instead favored \texttt{0x202000}, an alternative also selected by the default-handler heuristic.
Closer inspection revealed that the ELF-derived reference includes a \texttt{0x2000}-byte prefix absent from the raw image.
Consequently, call and vector-table evidence agreed with the recorded base, while strings and the default-handler pattern favored the actual placement.
This shows that reference agreement can reflect shared assumptions rather than establish correctness.

\insight[ins:discussion:principledrecovery]{%
    Combining recovery cues can distinguish between candidates that a single cue cannot.
    However, even when one candidate scores highest, this may reflect an assumption shared by the cues and the validation reference.
    A metadata value can only be uniquely identified if the assumptions allow the correct value and the evidence rules out all alternatives.
}

\subsection{Open Challenges}
\label{sec:discussion:open_challenges}

\parai{\openchallenge{} -- Clarifying the boundary between assumed and recoverable metadata.}
The field currently lacks a systematic basis for distinguishing between metadata that must be assumed, metadata that can be recovered in practice, and metadata whose outsourcing fundamentally changes the scope of a method.
Our backend-sensitivity evaluation in~\S\ref{sec:discussion:current:assumptions}, together with observations from prior work~\cite{friebertshauser2021polypyus,sivakumaran2021argxtract}, reinforces this point: external tooling is useful, but it also embeds assumptions that become part of the method boundary.
\textit{The open challenge is therefore to establish which metadata can be inferred under given analysis conditions and which must remain explicit prerequisites.}
Future research should systematically vary the available target knowledge and analysis capabilities while keeping the firmware and recovery objective fixed.
This would help distinguish prerequisites required by a particular recovery approach from metadata already established by the surrounding analysis pipeline.

\parai{\openchallenge{} -- Toward principled and comparable metadata recovery approaches.}
\textit{A central challenge is to formulate context analysis in ways that separate reusable inference from target-specific heuristics.}
As shown in~\S\ref{sec:approaches}, approaches addressing the same metadata may recover different properties, while approaches seeking the same result may rely on different recovery evidence.
Future research should explicitly define the intended recovery target, its assumptions, and the evidence supporting its inference.
Evaluating these approaches against independently verified firmware that varies the relevant evidence would help establish which ambiguities they resolve and which remain.

\parai{\openchallenge{} -- Aligning firmware datasets with recovery anchors.}
\textit{The unresolved challenge is to determine whether variation in firmware datasets actually changes the evidence on which metadata recovery depends.}
\texttt{TaiE}~\cite{huang2024taie} examines differences in call-graph structure across datasets, and \texttt{Moye}~\cite{huang2025moye} evaluates function identification across compiler optimization levels.
Appendix~\ref{sec:appendix:firmware_datasets:built_firmware} records further build dimensions reported in prior work.
Even when two builds use different optimization levels, they may still expose the same recognizable function prologues.
For a prologue-based method, an evaluation could measure how often recognizable prologues occur at each optimization level and report function-entry recall separately for functions with and without them.
This would show how much aggregate recall depends on the proportion of functions that exhibit the cue and help identify which additional images would test behavior the dataset covers poorly.

\parai{\openchallenge{} -- Supporting stronger transfer claims to unlabeled firmware.}
Applying metadata recovery to previously unseen firmware demonstrates applicability, but does not necessarily establish correctness.
Generalizing results from labeled corpora assumes that recovery remains reliable across relevant firmware variation.
Where independent references are available, correctness can be assessed for the metadata they cover; otherwise, plausibility checks may help rule out certain errors.
However, the \texttt{Contiki-NG} cases in~\S\ref{sec:discussion:principled_recovery} show that different recovery evidence can agree because of shared assumptions about image placement.
The unresolved challenge is therefore to establish how reliably such checks distinguish correct metadata from plausible but incorrect alternatives.
Future research should evaluate these checks against independently verified firmware while varying recovery-relevant properties and reference assumptions, establishing which errors they can detect when independent references are unavailable.

\subsection{Recommendations}
\label{sec:discussion:recommendations}

\parai{\recommendation{} -- Future work must explicitly state its threat model including assumptions about prerequisites for metadata.}
Our provisioning analysis (\S\ref{sec:prerequisites}) and the two \texttt{FirmUSB} implementations (\S\ref{sec:discussion:current:assumptions}) show that analyses pursuing the same objective may depend on different metadata being supplied beforehand.
Future work must therefore explicitly state which metadata it assumes rather than recovers and include these prerequisites in its threat model and scope.
Authors should specify whether that metadata comes from tooling, target knowledge, vendor resources, or reference corpora so readers can assess how these assumptions may constrain applicability.
Making these prerequisites explicit in the threat model and scope of the paper prevents hidden setup conditions from being implicitly treated as part of the method's capabilities, as illustrated in~\cite{scharnowski2025gdma}.

\parai{\recommendation{} -- Metadata recovery approaches require clear boundaries for reproducibility and cross-paper comparability.}
Our backend comparison (\S\ref{sec:discussion:current:assumptions}) shows that the contribution of a recovery approach depends on which function entries the backend already identifies.
Future work should therefore report the backend baseline and clearly distinguish what the recovery approach contributes beyond the capabilities of the surrounding analysis pipeline.
In particular, this includes clearly stating the recovery target, dependencies on other metadata, and validation evidence independent of overall pipeline success.
Without a clear boundary around the proposed approaches, cross-paper comparison, reproducibility, and failure attribution effectively break down.

\parai{\recommendation{} -- Validation must be aligned with the recovery claims being made.}
Our validation analysis (\S\ref{sec:validation}) and image base address investigation (\S\ref{sec:discussion:principled_recovery}) show that applying recovery to additional firmware does not necessarily extend its correctness assessment, while agreement with a reference can reflect shared assumptions.
Future work should therefore clearly distinguish how recovered metadata is checked, which reference information is available, and on which firmware the evaluation is conducted.
In particular, authors should establish which recovery errors their validation can identify and whether the available references independently support the claimed correctness.
To substantiate transfer to new firmware, evaluations should vary the properties on which recovery depends and assess whether the approach continues to recover the intended metadata correctly.
Where independent references are unavailable, the limitations of alternative validation evidence must be made explicit rather than treating successful application as evidence of correctness.
\section{Conclusion}
\label{sec:conclusion}
This paper shows that a successful analysis of stripped monolithic firmware can rely on a partial interpretation of the image.
By examining $84$ papers across eight metadata classes, we trace how supplied metadata narrows the recovery problem, how methods distinguish among the remaining possibilities, and how studies check the recovered outputs.
Our case studies show that the same recovery method can contribute differently across analysis backends and that several recovery cues can agree because they share an assumption with the reference.
A method can therefore be applied across an entire firmware collection while the evidence for reliable recovery covers a narrower set of outputs and build conditions.
We recommend stating prerequisites explicitly, checking recovered outputs independently, and testing transfer by varying the firmware properties on which recovery depends.

\section*{Acknowledgments}
This work was supported by the RWTÜV Foundation (project number: S0189/10037/2021) and Deutsche Forschungsgemeinschaft (DFG, German Research Foundation) under Germany's Excellence Strategy - EXC 2092 CASA - 390781972.
This work has been partially supported by the Dutch Ministry of Economic Affairs and Climate Policy (EZK) through the AVR project “FirmPatch”, and by the HIVA project (Vidi TTW No. 22249) financed by the Dutch Research Council (NWO) under the grant \url{https://doi.org/10.61686/LMSYB97788}.

\bibliographystyle{IEEEtran}
\bibliography{references}

\appendices

\section{Firmware Datasets}
\label{sec:appendix:firmware_datasets}

This appendix summarizes the distribution of firmware datasets reported by papers that directly validate at least one recovered metadata output.
It also describes the composition of the author-built datasets.

\subsection{Firmware Dataset Distribution}
\label{sec:appendix:firmware_datasets:distribution}
\autoref{tab:appendix:dataset_numbers} summarizes reported firmware counts for $32$ papers that directly validate at least one recovered metadata output.
Counts are grouped by firmware provenance (research, product, unspecified, or mixed) and, where applicable, by how the firmware was obtained.
Of these papers, $23$ report counts in the research category and $19$ in the product category, with $12$ reporting separate counts in both.
Dataset records may overlap, so an image can contribute to multiple counts.
Reference availability is assessed separately for recovered outputs (\autoref{sec:validation:taxonomy}).
For example, \texttt{FirmXRay}~\cite{wen2020firmxray} reports $793$ product firmware images and compares recovered base addresses against reference values for $42$ of them.
\begin{table}[!h]
    \centering
    \caption{Reported firmware counts for papers directly validating metadata recovery.}
    \label{tab:appendix:dataset_numbers}

    \begingroup
        \footnotesize
        \setlength{\tabcolsep}{2pt}
        \setbox0=\hbox{%
            \begin{tabular}{|l|cccc|cccc|cccc|cccc|}
                \hline
                \multirow{2}{*}{\textbf{Paper}} & \multicolumn{4}{c|}{\textbf{Research}} &
                    \multicolumn{4}{c|}{\textbf{Product}} & \multicolumn{4}{c|}{\textbf{Unsp.}} &
                    \multicolumn{4}{c|}{\textbf{Mixed}} \\
                \cline{2-17}
                & \textbf{B} & \textbf{C} & \textbf{O} & \textbf{K}
                    & \textbf{B} & \textbf{C} & \textbf{O} & \textbf{K}
                    & \textbf{B} & \textbf{C} & \textbf{O} & \textbf{K}
                    & \textbf{B} & \textbf{C} & \textbf{O} & \textbf{K} \\
                \hline
                \rowcolor{lightrow}[\dimexpr\tabcolsep-\arrayrulewidth\relax][\dimexpr\tabcolsep-\arrayrulewidth\relax]
                \texttt{FirmUSB}~\cite{hernandez2017firmusb} & -- & 1 & 1 &  & \multicolumn{2}{c}{} & -- & -- & \multicolumn{2}{c}{} & -- & -- & -- & -- & -- &  \\
                \texttt{FirmXRay}~\cite{wen2020firmxray} & -- & -- & -- &  & \multicolumn{2}{c}{} & -- & 793 & \multicolumn{2}{c}{} & -- & -- & -- & -- & -- &  \\
                \rowcolor{lightrow}[\dimexpr\tabcolsep-\arrayrulewidth\relax][\dimexpr\tabcolsep-\arrayrulewidth\relax]
                \texttt{HALucinator}~\cite{clements2020halucinator} & 16 & -- & -- &  & \multicolumn{2}{c}{} & -- & -- & \multicolumn{2}{c}{} & -- & -- & -- & -- & -- &  \\
                \texttt{argXtract}~\cite{sivakumaran2021argxtract} & 28 & -- & -- &  & \multicolumn{2}{c}{} & 1 & 255 & \multicolumn{2}{c}{} & -- & -- & -- & -- & -- &  \\
                \rowcolor{lightrow}[\dimexpr\tabcolsep-\arrayrulewidth\relax][\dimexpr\tabcolsep-\arrayrulewidth\relax]
                \texttt{Incision}~\cite{thomas2021cutting} & 10 & -- & -- &  & \multicolumn{2}{c}{} & -- & 2 & \multicolumn{2}{c}{} & -- & -- & -- & -- & -- &  \\
                \texttt{DICE}~\cite{mera2021dice} & -- & 83 & -- &  & \multicolumn{2}{c}{} & 7 & -- & \multicolumn{2}{c}{} & -- & -- & -- & -- & -- &  \\
                \rowcolor{lightrow}[\dimexpr\tabcolsep-\arrayrulewidth\relax][\dimexpr\tabcolsep-\arrayrulewidth\relax]
                \texttt{Polypyus}~\cite{friebertshauser2021polypyus} & -- & -- & -- &  & \multicolumn{2}{c}{} & -- & 20 & \multicolumn{2}{c}{} & -- & -- & -- & -- & -- &  \\
                \texttt{FANDEMIC}~\cite{tsang2022fandemic} & 3 & -- & -- &  & \multicolumn{2}{c}{} & -- & -- & \multicolumn{2}{c}{} & -- & -- & -- & -- & -- &  \\
                \rowcolor{lightrow}[\dimexpr\tabcolsep-\arrayrulewidth\relax][\dimexpr\tabcolsep-\arrayrulewidth\relax]
                \texttt{FirmWire}~\cite{hernandez2022firmwire} & -- & -- & -- &  & \multicolumn{2}{c}{} & -- & 229 & \multicolumn{2}{c}{} & -- & -- & -- & -- & -- &  \\
                \texttt{Fuzzware}~\cite{scharnowski2022fuzzware} & 10 & 46 & -- &  & \multicolumn{2}{c}{} & -- & -- & \multicolumn{2}{c}{} & -- & 21 & -- & -- & -- &  \\
                \rowcolor{lightrow}[\dimexpr\tabcolsep-\arrayrulewidth\relax][\dimexpr\tabcolsep-\arrayrulewidth\relax]
                \texttt{HEAPSTER}~\cite{gritti2022heapster} & -- & 20 & -- &  & \multicolumn{2}{c}{} & -- & 799 & \multicolumn{2}{c}{} & -- & -- & -- & -- & -- &  \\
                \texttt{RTOSExtracter}~\cite{xie2022rtosextracter} & 275 & -- & -- &  & \multicolumn{2}{c}{} & -- & -- & \multicolumn{2}{c}{} & -- & -- & -- & -- & -- &  \\
                \rowcolor{lightrow}[\dimexpr\tabcolsep-\arrayrulewidth\relax][\dimexpr\tabcolsep-\arrayrulewidth\relax]
                \texttt{BaseComp}~\cite{kim2023basecomp} & 1 & -- & -- &  & \multicolumn{2}{c}{} & -- & 15 & \multicolumn{2}{c}{} & -- & -- & -- & -- & -- &  \\
                \texttt{MCU-IO}~\cite{sun2023feature} & 10 & -- & -- &  & \multicolumn{2}{c}{} & -- & -- & \multicolumn{2}{c}{} & -- & -- & -- & -- & -- &  \\
                \rowcolor{lightrow}[\dimexpr\tabcolsep-\arrayrulewidth\relax][\dimexpr\tabcolsep-\arrayrulewidth\relax]
                \texttt{Shimware}~\cite{gustafson2023shimware} & -- & -- & -- &  & \multicolumn{2}{c}{} & -- & 3 & \multicolumn{2}{c}{} & -- & -- & -- & 17 & -- &  \\
                \texttt{FFXE}~\cite{tsang2024ffxe} & 36 & -- & -- &  & \multicolumn{2}{c}{} & -- & 11 & \multicolumn{2}{c}{} & -- & -- & -- & -- & -- &  \\
                \rowcolor{lightrow}[\dimexpr\tabcolsep-\arrayrulewidth\relax][\dimexpr\tabcolsep-\arrayrulewidth\relax]
                \texttt{Firmline}~\cite{balgavy2024firmline} & -- & -- & -- &  & \multicolumn{2}{c}{} & -- & 21,326 & \multicolumn{2}{c}{} & -- & 429 & -- & -- & -- &  \\
                \texttt{FirmPorter}~\cite{xin2024firmporter} & 6 & -- & -- &  & \multicolumn{2}{c}{} & -- & 5 & \multicolumn{2}{c}{} & -- & -- & -- & -- & -- &  \\
                \rowcolor{lightrow}[\dimexpr\tabcolsep-\arrayrulewidth\relax][\dimexpr\tabcolsep-\arrayrulewidth\relax]
                \texttt{SplITS}~\cite{farrelly2023splits} & -- & -- & -- &  & \multicolumn{2}{c}{} & -- & -- & \multicolumn{2}{c}{} & 24 & -- & -- & -- & -- &  \\
                \texttt{TaiE}~\cite{huang2024taie} & 1,021 & -- & -- &  & \multicolumn{2}{c}{} & -- & 48 & \multicolumn{2}{c}{} & -- & 36 & -- & -- & -- &  \\
                \rowcolor{lightrow}[\dimexpr\tabcolsep-\arrayrulewidth\relax][\dimexpr\tabcolsep-\arrayrulewidth\relax]
                \texttt{RealworldFirmware}~\cite{nino2024unveiling} & -- & -- & -- &  & \multicolumn{2}{c}{} & -- & 3,692 & \multicolumn{2}{c}{} & -- & -- & -- & -- & -- &  \\
                \texttt{MemIdent}~\cite{cai2025coding} & -- & -- & -- &  & \multicolumn{2}{c}{} & -- & 44 & \multicolumn{2}{c}{} & -- & -- & -- & -- & -- &  \\
                \rowcolor{lightrow}[\dimexpr\tabcolsep-\arrayrulewidth\relax][\dimexpr\tabcolsep-\arrayrulewidth\relax]
                \texttt{FBFISADetector}~\cite{yang2025fbfisadetector} & 312 & -- & -- &  & \multicolumn{2}{c}{} & -- & -- & \multicolumn{2}{c}{} & -- & -- & -- & 870 & -- &  \\
                \texttt{frameD}~\cite{van2024framed} & -- & -- & -- &  & \multicolumn{2}{c}{} & -- & -- & \multicolumn{2}{c}{} & -- & -- & -- & 536 & -- &  \\
                \rowcolor{lightrow}[\dimexpr\tabcolsep-\arrayrulewidth\relax][\dimexpr\tabcolsep-\arrayrulewidth\relax]
                \texttt{GDMA}~\cite{scharnowski2025gdma} & 25 & 77 & -- &  & \multicolumn{2}{c}{} & -- & -- & \multicolumn{2}{c}{} & -- & 6 & -- & -- & -- &  \\
                \texttt{Moye}~\cite{huang2025moye} & 5,525 & -- & -- &  & \multicolumn{2}{c}{} & -- & 48 & \multicolumn{2}{c}{} & -- & 36 & -- & -- & -- &  \\
                \rowcolor{lightrow}[\dimexpr\tabcolsep-\arrayrulewidth\relax][\dimexpr\tabcolsep-\arrayrulewidth\relax]
                \texttt{BareDFU}~\cite{xue2025update} & 10 & -- & -- &  & \multicolumn{2}{c}{} & -- & 1,091 & \multicolumn{2}{c}{} & -- & -- & -- & -- & -- &  \\
                \texttt{Ta'veren}~\cite{dong2026discovering} & 23 & -- & -- &  & \multicolumn{2}{c}{} & -- & 2 & \multicolumn{2}{c}{} & -- & -- & -- & -- & -- &  \\
                \rowcolor{lightrow}[\dimexpr\tabcolsep-\arrayrulewidth\relax][\dimexpr\tabcolsep-\arrayrulewidth\relax]
                \texttt{DyMA-Fuzz}~\cite{farrelly2026dyma} & 3 & 80 & -- &  & \multicolumn{2}{c}{} & -- & -- & \multicolumn{2}{c}{} & -- & 17 & -- & -- & -- &  \\
                \texttt{Firmvenom}~\cite{zuo2026firmvenom} & 5 & -- & -- &  & \multicolumn{2}{c}{} & -- & 3 & \multicolumn{2}{c}{} & -- & 5 & -- & -- & -- &  \\
                \rowcolor{lightrow}[\dimexpr\tabcolsep-\arrayrulewidth\relax][\dimexpr\tabcolsep-\arrayrulewidth\relax]
                \texttt{HESTIA}~\cite{brinza2026hestia} & 25 & 44 & -- &  & \multicolumn{2}{c}{} & -- & -- & \multicolumn{2}{c}{} & -- & 76 & -- & -- & -- &  \\
                \texttt{FIDO}~\cite{shen2026stop} & -- & 87 & -- & \multirow{-32}{*}{\rotatebox{90}{\textit{Not Applicable}}} & \multicolumn{2}{c}{\multirow{-32}{*}{\rotatebox{90}{\textit{Not Applicable}}}} & -- & -- & \multicolumn{2}{c}{\multirow{-32}{*}{\rotatebox{90}{\textit{Not Applicable}}}} & -- & 25 & -- & -- & -- & \multirow{-32}{*}{\rotatebox{90}{\textit{Not Applicable}}} \\
                \hline

                \multicolumn{17}{l}{\textbf{B}: built firmware. \textbf{C}: collected firmware. \textbf{O}: other acquisitions. \textbf{K}: built or collected.}

            \end{tabular}%
        }
        \ifdim\wd0>\columnwidth
            \resizebox{\columnwidth}{!}{\box0}
        \else
            \box0
        \fi
    \endgroup
\end{table}

\subsection{Built Firmware Composition}
\label{sec:appendix:firmware_datasets:built_firmware}
\autoref{tab:validation:dataset_content} describes 24 author-built datasets from 19 papers.
For each dataset, we record the image count, architecture (e.g., ARM Cortex-M0, Cortex-M3, and MIPS), device platform (e.g., \texttt{STM32F103RB} and \texttt{Nordic nRF52832}), build tools and environments, and compilation configuration.
Build tools and environments include compilers such as Clang and GCC and development environments such as Atmel Studio~7.
Compilation configurations include optimization flags (e.g., \texttt{-O0}, \texttt{-O1}, \texttt{-O2}, \texttt{-O3}, and \texttt{-Os}) and named build profiles.
We also record software, including operating systems (e.g., RIOT, FreeRTOS, and Zephyr), SDKs, libraries, and applications.
Filled, half-filled, and empty circles indicate multiple listed values, one listed value or description, and an unreported field, respectively.
For example, the $4{,}291$-image dataset from \texttt{Moye}~\cite{huang2025moye} lists multiple values for compilation configuration and software, while the $16$-image dataset from \texttt{HALucinator}~\cite{clements2020halucinator} lists multiple values in all five fields.
These reported build settings help assess whether a dataset covers the firmware properties on which a recovery approach relies.
\begin{table}[!h]
    \centering
    \caption{Composition of author-built firmware datasets.}
    \label{tab:validation:dataset_content}

    \begingroup
        \footnotesize
        \setlength{\tabcolsep}{2pt}
        \setbox0=\hbox{%
            \begin{tabular}{|l|r|c|c|c|c|c|}
                \hline
                \multicolumn{2}{|c|}{\textbf{Built Dataset}} &
                    \multicolumn{5}{c|}{\textbf{Reported Composition}} \\
                \hline
                \textbf{Paper} & \textbf{Count} & \textbf{Arch.} &
                    \textbf{Plat.} & \textbf{Build.} & \textbf{Opt.} & \textbf{SW} \\
                \hline

                \rowcolor{lightrow}[\dimexpr\tabcolsep-\arrayrulewidth\relax][\dimexpr\tabcolsep-\arrayrulewidth\relax]
                \texttt{HALucinator}~\cite{clements2020halucinator} & 16 & \SCIRCLE & \SCIRCLE & \SCIRCLE & \SCIRCLE & \SCIRCLE \\
                \hline
                \texttt{argXtract}~\cite{sivakumaran2021argxtract} & 28 & \SCIRcle & \SCIRCLE & \SCIRCLE & \SCircle & \SCIRCLE \\
                \hline
                \rowcolor{lightrow}[\dimexpr\tabcolsep-\arrayrulewidth\relax][\dimexpr\tabcolsep-\arrayrulewidth\relax]
                \texttt{Incision}~\cite{thomas2021cutting} & 10 & \SCIRcle & \SCIRcle & \SCircle & \SCircle & \SCIRCLE \\
                \hline
                \texttt{FANDEMIC}~\cite{tsang2022fandemic} & 3 & \SCIRcle & \SCIRcle & \SCircle & \SCircle & \SCIRcle \\
                \hline
                \rowcolor{lightrow}[\dimexpr\tabcolsep-\arrayrulewidth\relax][\dimexpr\tabcolsep-\arrayrulewidth\relax]
                \texttt{Fuzzware}~\cite{scharnowski2022fuzzware} & 10 & \SCIRcle & \SCIRCLE & \SCircle & \SCircle & \SCIRcle \\
                \hline
                \texttt{RTOSExtracter}~\cite{xie2022rtosextracter} & 275 & \SCIRcle & \SCircle & \SCIRCLE & \SCIRCLE & \SCIRCLE \\
                \hline
                \rowcolor{lightrow}[\dimexpr\tabcolsep-\arrayrulewidth\relax][\dimexpr\tabcolsep-\arrayrulewidth\relax]
                \texttt{BaseComp}~\cite{kim2023basecomp} & 1 & \SCIRcle & \SCircle & \SCircle & \SCircle & \SCIRcle \\
                \hline
                \texttt{MCU-IO}~\cite{sun2023feature} & 10 & \SCIRcle & \SCIRCLE & \SCircle & \SCircle & \SCIRCLE \\
                \hline
                \rowcolor{lightrow}[\dimexpr\tabcolsep-\arrayrulewidth\relax][\dimexpr\tabcolsep-\arrayrulewidth\relax]
                & 32 & \SCIRcle & \SCIRcle & \SCIRcle & \SCIRCLE & \SCIRcle \\
                \rowcolor{lightrow}[\dimexpr\tabcolsep-\arrayrulewidth\relax][\dimexpr\tabcolsep-\arrayrulewidth\relax]
                \multirow{-2}{*}{\texttt{FFXE}~\cite{tsang2024ffxe}} & 4 & \SCIRcle & \SCIRcle & \SCIRcle & \SCIRCLE & \SCIRcle \\
                \hline
                \texttt{FirmPorter}~\cite{xin2024firmporter} & 6 & \SCircle & \SCIRCLE & \SCircle & \SCircle & \SCIRcle \\
                \hline
                \rowcolor{lightrow}[\dimexpr\tabcolsep-\arrayrulewidth\relax][\dimexpr\tabcolsep-\arrayrulewidth\relax]
                \texttt{TaiE}~\cite{huang2024taie} & 1,021 & \SCIRcle & \SCIRCLE & \SCircle & \SCIRcle & \SCIRCLE \\
                \hline
                \texttt{FBFISADetector}~\cite{yang2025fbfisadetector} & 312 & \SCIRcle & \SCIRcle & \SCIRcle & \SCircle & \SCIRcle \\
                \hline
                \rowcolor{lightrow}[\dimexpr\tabcolsep-\arrayrulewidth\relax][\dimexpr\tabcolsep-\arrayrulewidth\relax]
                & 15 & \SCIRcle & \SCIRCLE & \SCircle & \SCircle & \SCIRcle \\
                \rowcolor{lightrow}[\dimexpr\tabcolsep-\arrayrulewidth\relax][\dimexpr\tabcolsep-\arrayrulewidth\relax]
                \multirow{-2}{*}{\texttt{GDMA}~\cite{scharnowski2025gdma}} & 10 & \SCircle & \SCircle & \SCircle & \SCircle & \SCIRcle \\
                \hline
                & 1,234 & \SCIRcle & \SCircle & \SCircle & \SCIRcle & \SCIRCLE \\
                \multirow{-2}{*}{\texttt{Moye}~\cite{huang2025moye}} & 4,291 & \SCIRcle & \SCircle & \SCircle & \SCIRCLE & \SCIRCLE \\
                \hline
                \rowcolor{lightrow}[\dimexpr\tabcolsep-\arrayrulewidth\relax][\dimexpr\tabcolsep-\arrayrulewidth\relax]
                \texttt{BareDFU}~\cite{xue2025update} & 10 & \SCircle & \SCircle & \SCircle & \SCircle & \SCIRcle \\
                \hline
                & 18 & \SCIRCLE & \SCircle & \SCIRCLE & \SCircle & \SCIRCLE \\
                & 4 & \SCIRCLE & \SCircle & \SCircle & \SCircle & \SCIRcle \\
                \multirow{-3}{*}{\texttt{Ta'veren}~\cite{dong2026discovering}} & 1 & \SCIRcle & \SCIRcle & \SCircle & \SCircle & \SCIRcle \\
                \hline
                \rowcolor{lightrow}[\dimexpr\tabcolsep-\arrayrulewidth\relax][\dimexpr\tabcolsep-\arrayrulewidth\relax]
                \texttt{DyMA-Fuzz}~\cite{farrelly2026dyma} & 3 & \SCircle & \SCircle & \SCircle & \SCircle & \SCIRcle \\
                \hline
                \texttt{Firmvenom}~\cite{zuo2026firmvenom} & 5 & \SCIRcle & \SCIRCLE & \SCircle & \SCircle & \SCIRCLE \\
                \hline
                \rowcolor{lightrow}[\dimexpr\tabcolsep-\arrayrulewidth\relax][\dimexpr\tabcolsep-\arrayrulewidth\relax]
                \texttt{HESTIA}~\cite{brinza2026hestia} & 25 & \SCIRcle & \SCIRcle & \SCIRcle & \SCIRCLE & \SCIRcle \\
                \hline

                \multicolumn{7}{l}{\footnotesize \SCIRCLE: multiple reported values. \SCIRcle: one reported value. \SCircle: not reported.}

            \end{tabular}%
        }
        \leavevmode
        \ifdim\wd0>\columnwidth
            \resizebox{\columnwidth}{!}{\box0}
        \else
            \box0
        \fi
    \endgroup
\end{table}

\end{document}